%% file: main.tex
\documentclass[11pt,a4paper]{article}
\usepackage[preprint]{acl}
\usepackage{times}
\usepackage{latexsym}
\usepackage[T1]{fontenc}
\usepackage[utf8]{inputenc}
\usepackage{microtype}
\usepackage{inconsolata}
\usepackage{graphicx}
\usepackage{dblfloatfix}
\usepackage{booktabs}
\usepackage{amsmath}
\usepackage{amssymb}
\usepackage{multirow}
\usepackage{array}
\usepackage{xcolor}
\usepackage{listings}
\usepackage{tikz}
\usetikzlibrary{arrows.meta,positioning,shapes.geometric,calc,fit}

\newcommand{\bench}{\texttt{SpaghettiCodeBench}}
\newcommand{\refrepo}{\texttt{ref41}}

\title{Solving Tasks or Building Spaghetti Repositories?\\
\bench{}: Benchmarking Repository Maintainability\\Beyond Task Completion}

\author{
  \textbf{Qiliang Liang\textsuperscript{1,2}},
  \textbf{Jianyong Xia\textsuperscript{2,3}},
  \textbf{Kewen Zhu\textsuperscript{4}},
  \textbf{Zhihao Li\textsuperscript{5}},
  \textbf{Zhong Liang\textsuperscript{1}},\\
  \textbf{Zongchao Chen\textsuperscript{2}},
  \textbf{Ran Le\textsuperscript{2}},
  \textbf{Yang Song\textsuperscript{2,*}},
  \textbf{Tao Zhang\textsuperscript{2}},
  \textbf{Yunfang Wu\textsuperscript{1,*}},
  \textbf{Yang Liu\textsuperscript{1,*}}\\
  \textsuperscript{1}Peking University,
  \textsuperscript{2}Nanbeige Lab, BOSS Zhipin,
  \textsuperscript{3}Southeast University,\\
  \textsuperscript{4}Tianjin University,
  \textsuperscript{5}Harbin Institute of Technology\\
  \small{
    \href{mailto:lql.pkucs@gmail.com}{lql.pkucs@gmail.com}
  }
}

\makeatletter
\g@addto@macro\@thanks{%
  \begingroup\footnotetext{*Corresponding authors.}\endgroup}
\makeatother

\begin{document}
\maketitle

\input{sections/00_abstract}
\input{sections/01_introduction}
\input{sections/02_related_work}
\input{sections/03_benchmark}

\input{sections/04_experiments}
\input{sections/05_conclusion}
\input{sections/06_limitations_ethics}

\bibliography{custom}

\appendix
\setcounter{topnumber}{3}
\setcounter{bottomnumber}{3}
\setcounter{totalnumber}{5}
\setcounter{dbltopnumber}{3}
\renewcommand{\topfraction}{0.95}
\renewcommand{\dbltopfraction}{0.95}
\renewcommand{\dblfloatpagefraction}{0.90}
\renewcommand{\bottomfraction}{0.95}
\renewcommand{\textfraction}{0.05}
\renewcommand{\floatpagefraction}{0.90}
\setlength{\textfloatsep}{4pt plus 1pt minus 1pt}
\setlength{\floatsep}{3pt plus 1pt minus 1pt}
\setlength{\intextsep}{3pt plus 1pt minus 1pt}
\input{sections/07_appendix}

\end{document}

%% file: sections/00_abstract.tex
\begin{abstract}
Coding agents increasingly build repositories whose code becomes the starting point for future work, yet benchmarks usually score only passing immediate tests. 
This overlooks verbose, duplicated, or tangled \textit{spaghetti code}  until a later maintainer must understand or extend it.
To measure downstream maintainability directly, we present \bench{}, a two-stage benchmark that decouples from-zero repository construction from independent maintenance.
Across 30 task families, builders construct repositories over cumulative requirements, and independent maintainers then solve future maintenance tasks under a fixed 20-turn budget on each repository and a clean reference.
We evaluate maintainability primarily through maintenance success (\textbf{\texttt{Future Pass@20}}) and token cost relative to the reference (\textbf{\texttt{Token Tax}}).
Across 13 builder models, \textbf{\texttt{Future Pass@20}} ranges from 50.3\% to 76.0\%, below the 93.3\% reference rate, and successful edits require $1.09\times$ to $1.95\times$ as many tokens as the reference.
Diagnostic analysis shows that contract violations account for most failures, and higher structural burden in the built codebases correlates with higher token cost.
In summary, this work provides a reproducible testbed for evaluating and developing coding agents that support sustainable software evolution beyond immediate task completion. The code and data are available at \url{https://github.com/COOLPKU/SpaghettiCodeBench}.
\end{abstract}

%% file: sections/01_introduction.tex
\section{Introduction}
\label{sec:intro}

Coding agents increasingly build and evolve persistent software repositories~\citep{jimenez2024swebench,yang2024sweagent,wang2025openhands,shen2026evocodebench}.
In such repositories, passing immediate tests is not enough: locally valid changes can still accumulate technical debt and tangled \textit{spaghetti code} that impede subsequent work~\citep{lehman1980programs,cunningham1992wycash,parnas1994software,fowler2018refactoring}.
ISO/IEC~25010 captures this downstream impact through two facets of maintainability: \emph{analyzability} (how easily code can be understood) and \emph{modifiability} (how reliably it can be changed)~\citep{iso25010}.
For coding agents, they become two measurable downstream outcomes: the interaction cost required to understand and modify existing code, and the success rate on future maintenance tasks.

However, existing benchmarks fail to isolate and measure these downstream outcomes reliably:
First, benchmarks grounded in existing repositories either score a single terminal patch~\citep{jimenez2024swebench,zhang2025swebenchlive,zan2025multiswebench}, leaving downstream maintenance unmeasured, or layer iterative edits onto mature codebases~\citep{chen2026sweci}, where legacy code confounds the debt introduced by the agent;
Second, even multi-round iterative benchmarks let the same agent extend its own workspace~\citep{shen2026evocodebench,orlanski2026slop}, conflating repository quality with maintainer capability.

\begin{figure*}[t]
\centering
\includegraphics[width=\textwidth]{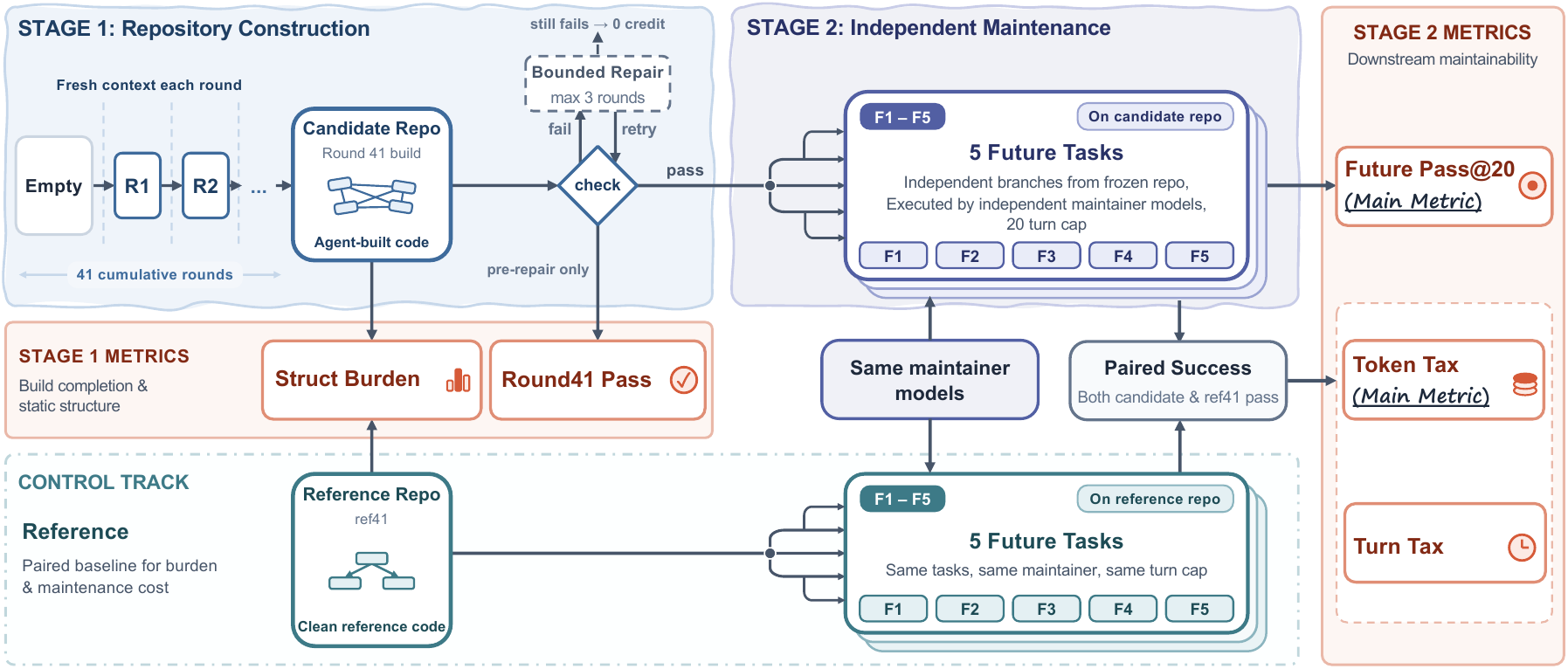}
\caption{Workflow and metric layout of \bench{}.
In Stage~1, a builder constructs a repository from scratch over 41 cumulative rounds, with final build pass rate and static burden scored before any bounded repair.
In Stage~2, independent maintainers attempt five future tasks within 20 turns on each passing repository and on a clean reference (\refrepo{}), yielding maintenance success alongside relative token and turn costs.}
\label{fig:pipeline}
\end{figure*}

To address these limitations, we introduce \bench{}, a two-stage benchmark that evaluates repository maintainability by decoupling from-zero repository construction from independent maintenance.
In Stage~1, a builder agent constructs a repository from an empty workspace over 41 cumulative requirements (an initial baseline in Round~1 followed by 40 cumulative extensions) in fresh contexts each round, ensuring that all structural decisions originate from the builder and that the codebase serves as its sole cross-round memory.
In Stage~2, a fixed panel of independent maintainers tackles held-out future tasks from the frozen repository under a 20-turn budget, alongside paired control runs on \refrepo{}, a clean reference implementation of the same specification.
Across Python, C, Go, and Bash, \bench{} spans 30 task families drawn from real-world software specifications, totaling 1,230 build rounds and 150 future tasks.

\bench{} reports two primary metrics and three diagnostics.
\textbf{\texttt{Future Pass@20}} measures maintenance success under the 20-turn budget, and \textbf{\texttt{Token Tax}} measures the ratio of tokens spent on a built repository to those spent on \refrepo{} when the same maintainer succeeds on both.
Three diagnostics aid interpretation: the final Stage~1 test pass rate before any repair (\textbf{\texttt{Round41 Pass}}), static code complexity relative to \refrepo{} (\textbf{\texttt{Structural Burden}}, $B/B(\refrepo{})$), and relative turn count on paired successes (\textbf{\texttt{Turn Tax}}).
Figure~\ref{fig:pipeline} illustrates the complete workflow and metric layout.

Across 13 builder models, \textbf{\texttt{Future Pass@20}} ranges from 50.3\% to 76.0\%, well below the 93.3\% \refrepo{} rate, and paired successful edits require $1.09\times$ to $1.95\times$ as many tokens.
Strong build completion does not guarantee maintainability: even builders passing every Stage~1 verifier diverge widely in downstream \textbf{\texttt{Future Pass@20}} and split the lead between \textbf{\texttt{Future Pass@20}} and \textbf{\texttt{Token Tax}}.
On the same maintenance task, higher structural burden correlates with higher token cost, while its correlation with pass rate is much weaker.
Contract violations account for 82.8\% of executed maintenance failures. Sensitivity checks further indicate that neither doubling the turn budget nor adding periodic refactoring prompts eliminates these maintenance bottlenecks.

Our contributions are threefold:
\begin{itemize}
    \item \textbf{A benchmark for repository maintainability.} We release \bench{}, spanning 30 task families across four languages, which combines from-zero repository construction with future maintenance tasks.
    \item \textbf{A controlled evaluation design.} By pairing independent maintainers with clean reference repositories (\refrepo{}), we isolate codebase quality from maintainer capability to measure downstream maintenance success and interaction cost, alongside build and static structural diagnostics.
    \item \textbf{Evaluation findings across 13 builders.} We find that passing construction tests does not guarantee downstream maintainability: every builder trails \refrepo{} in maintenance pass rate and incurs higher token cost. Most failures stem from contract violations, and higher static structural burden correlates with higher token cost.
    
\end{itemize}

%% file: sections/02_related_work.tex
\section{Related Work}
\label{sec:related}

\subsection{Single-Issue Software Engineering Benchmarks}
\label{sec:related_single}

Current evaluation of coding agents centers on resolving individual issues in existing repositories.
SWE-bench established this paradigm by evaluating patches to real issues against repository unit tests~\citep{jimenez2024swebench}, driving rapid progress in autonomous software systems~\citep{yang2024sweagent,xia2024agentless,wang2025openhands}.
Subsequent benchmarks improve instance quality and task horizon in SWE-bench Verified and SWE-bench Pro~\citep{openai2024swebenchverified,deng2025swebenchpro}, while SWE-bench Live and Multi-SWE-bench refresh instances and extend language coverage~\citep{zhang2025swebenchlive,zan2025multiswebench}.
Other pipelines such as SWE-rebench, SWE-Gym, and SWE-smith scale up task generation and filtering~\citep{badertdinov2025swerebench,pan2024swegym,yang2025swesmith}.

\bench{} retains automated test verification, but shifts evaluation from isolated patches on mature repositories to downstream maintenance on codebases built by agents.

\subsection{Long-Horizon, From-Zero, and Multi-Turn Benchmarks}
\label{sec:related_long}

Several benchmarks extend evaluation beyond single-issue patches toward from-zero generation or multi-turn interaction.
Commit0 evaluates building entire libraries from specifications~\cite{zhao2024commit0}, whereas AppWorld, InterCode, and MINT focus on interactive tool use and execution dialogues~\cite{trivedi2024appworld,yang2023intercode,wang2024mint}.
CodePlan and RefactorBench examine multi-file planning and stateful refactoring~\cite{bairi2023codeplan,gautam2025refactorb} within a single episode on an existing codebase.
Closer to iterative software development, SWE-EVO and SWE-CI start from human-written repository histories, while SlopCodeBench starts from an empty workspace and tracks code quality as the same agent extends its own work~\cite{le2025sweevo,chen2026sweci,orlanski2026slop}.
The closest prior benchmark is EvoCode-Bench~\cite{shen2026evocodebench}, which runs 26 stateful tasks across 5 to 15 rounds with cumulative tests and compares continuation on an agent's own state against a reference state.

None of these benchmarks evaluates independent maintenance after construction.
\bench{} instead decouples construction from maintenance: independent maintainers solve future tasks on each built repository and on a clean reference under a fixed turn budget.

\subsection{Software Maintainability for Coding Agents}
\label{sec:related_static}

Complementing execution benchmarks, software engineering research has long modeled maintainability around analyzability and modifiability~\citep{iso25010}, tracing its decline to technical debt and software aging~\citep{lehman1980programs,cunningham1992wycash,parnas1994software,fowler2018refactoring} and estimating it through static complexity metrics~\citep{mccabe1976complexity,campbell2018cognitive}.
Recent empirical studies link these structural properties to coding agents, showing that code health predicts token cost in agentic review~\citep{heander2026codehealth} and that code comprehension remains a major bottleneck~\citep{balepur2026cabra}.
More directly, CodeThread replaces human starting code with agent code inside existing benchmarks and finds lower downstream resolution rates that traditional metrics poorly explain~\citep{patel2026maintainable}, while SWE-Maintain replays developer and agent histories on Python repositories and attributes subsequent drops mainly to inherited test failures~\citep{pan2026maintenance}.

Because these studies rely on existing benchmarks or mined histories, they do not isolate how repositories built from scratch under a shared specification affect an independent maintainer.
\bench{} addresses this gap by treating static structural burden as a diagnostic signal while measuring its practical impact through maintenance success and relative token cost.

Appendix~\ref{app:related} provides extended comparisons of \bench{} against related works.

%% file: sections/03_benchmark.tex
\section{The \bench{} Benchmark}
\label{sec:benchmark}
\subsection{Benchmark Overview and Design Rationale}
\label{sec:overview}
To isolate repository quality from maintainer capability, \bench{} decouples repository construction from independent maintenance across two stages, as illustrated in Figure~\ref{fig:pipeline}.
Each \emph{task family} $f$ defines a self-contained software project through a sequence of build requirements, five future maintenance tasks, and a canonical \emph{reference repository} denoted \refrepo{}.
In Stage~1, a \emph{builder} $b$ implements the build requirements from an empty workspace to produce a \emph{candidate repository}.
In Stage~2, an independent \emph{maintainer} $m$ solves the future tasks under a fixed turn budget on both the candidate repository and the same family's \refrepo{}.

\paragraph{Stage~1: Repository Construction.}

Each family starts from $R_0(f)$, containing only minimal scaffolding and no production code.
Construction spans 41 rounds, consisting of an initial baseline in Round~1 followed by 40 cumulative extensions.
At each round $r \in [1, 41]$, builder $b$ receives a fresh context, cumulative instructions $I_{1..r}$, and public prefix tests $T^{\text{pub}}_{1..r}$ without lookahead, updating the repository to snapshot $A_r$ for external verification.
For $r<41$, an intermediate verification failure does not end the build, so later rounds can repair earlier behavior.
After Round~41, the final acceptance verifier grades $A_{41}(f,b)$ to yield a binary pass/fail verdict $J_{41}(A_{41}) \in \{0,1\}$.
If $J_{41}=1$, $A_{41}$ directly becomes the \emph{frozen base} $A^{\text{base}}(f,b)$ for Stage~2.
Otherwise, the builder receives bounded repair of up to three additional rounds with fresh contexts using the failure output and public tests.
A successful repair supplies $A^{\text{base}}(f,b)$ without altering $J_{41}(A_{41})$.
If the repository still fails after bounded repair, it does not enter Stage~2, and its Stage~2 maintenance trials are counted as failures without execution.

\paragraph{Stage~2: Independent Maintenance.}

Once a repository passes Stage~1, its frozen base $A^{\text{base}}(f,b)$ is evaluated by a fixed panel of independent maintainer models $\mathcal{M}$ on five held-out, cross-cutting \emph{future tasks} $j \in \{1, \dots, 5\}$.
In each \emph{maintenance trial}, a maintainer $m \in \mathcal{M}$ starts in a fresh context without access to the builder's history, receiving a clean copy of $A^{\text{base}}(f,b)$ and task instruction $I^{\text{fut}}_j$.
Maintenance stops upon completion or at the $K=20$ turn limit, after which a hidden verifier $T^{\text{fut}}_j$ grades the saved snapshot.
Each maintainer also solves task $j$ on the same family's \refrepo{} under the same cap. This control trial is shared across builders.

\paragraph{Task Suite and Verification.}
\label{sec:construction}
\label{sec:calibration}
\bench{} comprises 30 task families across four languages (26 Python, 2 C, 1 Go, and 1 Bash build tool with C fixtures), totaling 1,230 build rounds and 150 future tasks (Table~\ref{tab:roster}).
Ten families are adapted from EvoCode-Bench~\citep{shen2026evocodebench}, and 20 are authored from open-source GitHub repositories by distilling each project into a self-contained core without external dependencies.
For each family, a dedicated script generates reference snapshots for all 41 rounds from the empty $R_0$ scaffold, yielding a compact \refrepo{} that implements all cumulative requirements using only the standard library and passes the full acceptance suite (Appendix~\ref{app:construction}).
Every build round specifies explicit input, output, and error contracts, and every future task pairs a hidden verifier with a private reference solution.
We validate all verifiers with executable checks to ensure test soundness, block localized workarounds, and eliminate undocumented reference assumptions.
Appendix~\ref{app:schema}, Appendix~\ref{app:construction}, Appendix~\ref{app:validity}, and Appendix~\ref{app:setup} provide family provenance, an example family walkthrough, full verification procedures, and sandbox settings.

\begin{table}[t]
\centering
\scriptsize
\setlength{\tabcolsep}{3pt}
\begin{tabular}{@{}lp{2.2cm}rr@{}}
\toprule
\textbf{Task source} & \textbf{Language (test runner)} & \textbf{Families} & \textbf{Build rounds} \\
\midrule
EvoCode-Bench (GitHub) & Python (pytest) & 6 & 246 \\
EvoCode-Bench (Theme) & C / Go / Bash+C (cc, go test, make) & 4 & 164 \\
Open-source GitHub & Python (pytest) & 20 & 820 \\
\midrule
\textbf{All sources} & \textbf{Python, C, Go, Bash} & \textbf{30} & \textbf{1,230} \\
\bottomrule
\end{tabular}
\caption{Dataset composition by task source, implementation language, and test runner. Each of the 30 families contributes five future tasks (150 total).}
\label{tab:roster}
\end{table}

\paragraph{Design rationales.}
To isolate and measure maintainability across Stages~1 and 2, some design choices we adopt are as follows:
\begin{enumerate}
    \item \textbf{From-zero construction.} Starting without production code avoids confounding from existing code, attributing every module boundary and structural tradeoff solely to the builder.
    \item \textbf{Long-horizon, fresh-context evolution.} Whereas short sequences hide quick fixes, 41 cumulative rounds grow the codebase enough for early shortcuts to impede later changes. Resetting context each round forces the builder to re-read its own code anew.
    \item \textbf{Bounded repair with frozen $J_{41}$.} Allowing up to three repair rounds keeps Stage~2 focused on working repositories without conflating maintainability with build failure, while fixing $J_{41}$ before repair prevents repaired repositories from counting as clean builds.
    \item \textbf{Independent, cross-cutting maintenance tasks.} Starting each of the five tasks from a fresh copy of $A^{\text{base}}$ prevents carryover between edits, while cross-cutting requirements force maintainers to engage with existing code.
    \item \textbf{Fixed maintainer panel.} Evaluating every repository with the same panel of independent maintainers holds maintainer capability constant and verifies that builder rankings remain consistent across different models.
    \item \textbf{Bounded turn budget.} The 20-turn cap gives clean implementations enough room to pass reliably while staying tight enough to expose comprehension friction on bloated code.
    \item \textbf{Paired reference controls.} Running the same tasks and maintainers on \refrepo{} gives each task an empirical baseline for both pass rate and cost.
\end{enumerate}

\subsection{Evaluation Metrics}
\label{sec:metrics}

We report two primary metrics from Stage~2 and three diagnostic metrics from Stages~1 and~2 without combining them into a single composite score.
Let each maintenance trial $\tau = (f,j,m)$ pair a task family $f$, one of its five future tasks $j$, and a maintainer $m \in \mathcal{M}$.
Appendix~\ref{app:metrics} details the measurement rules.

\paragraph{Primary metrics:}
\begin{enumerate}
    \item \textbf{\texttt{Future Pass@20}}. To measure whether an independent maintainer can reliably complete downstream changes under a fixed budget, this metric reports the fraction of all $150\,|\mathcal{M}|$ trials across the 30 families that pass hidden verification $T^{\text{fut}}_j$ within the 20-turn cap.
    \item \textbf{\texttt{Token Tax}}. Even when maintenance succeeds, bloated or unclear code forces maintainers to spend more context reading and editing. To capture this overhead, \textbf{\texttt{Token Tax}} compares cumulative input and output tokens $N_{\text{tok}}$ on trials where both the builder repository and its matched \refrepo{} control pass. Let $\mathcal{P}_b = \{\tau \mid \text{pass}(b,\tau) \land \text{pass}(\text{\refrepo{}},\tau)\}$ denote the paired success set. The metric is the median token ratio across paired trials:
    \begin{equation}
    \begin{aligned}
        &\mathrm{TokenTax}(b) = \operatorname*{median}_{\tau\in\mathcal{P}_b}
        \frac{N_{\text{tok}}(b,\tau)}{N_{\text{tok}}(\text{\refrepo{}},\tau)}.
    \end{aligned}
    \end{equation}
\end{enumerate}

\paragraph{Diagnostic metrics:}

\begin{enumerate}
    \item \textbf{\texttt{Round41 Pass}}. To measure initial build correctness before any bounded repair, this metric reports the fraction of evaluated families whose snapshot $A_{41}(f,b)$ passes final acceptance verification ($J_{41}=1$).

    \item \textbf{\texttt{Structural Burden}} ($B/B(\refrepo{})$). To quantify static code bloat relative to a clean implementation, this metric computes the mean ratio $B(A_{41}(f,b))/B(\refrepo{})$ across evaluated families. For any repository,
    \begin{equation}
    B = 1 + L + \frac{D}{40} + E + C, \label{eq:burden}
    \end{equation}
    where $L$ sums local control flow constructs in production code (defined per language), $D$ counts token positions covered by repeated 40-token spans (normalized by the 40-token window via $D/40$), $E$ counts statically resolved dependency edges among production files, and $C$ counts the subset of those edges participating in dependency cycles. The additive $1$ ensures a positive denominator for the ratio, and fixed unit weights across the four components keep $B$ interpretable as a structural measure (exact counting rules and edge case definitions appear in Appendix~\ref{app:burden_rules}).

    \item \textbf{\texttt{Turn Tax}}. To isolate interaction steps from token volume, this metric reports the median ratio of assistant turns $S$ over the same paired success set $\mathcal{P}_b$:
    \begin{equation}
    \begin{aligned}
        &\mathrm{TurnTax}(b) = \operatorname*{median}_{\tau\in\mathcal{P}_b}
        \frac{S(b,\tau)}{S(\text{\refrepo{}},\tau)}.
    \end{aligned}
    \end{equation}
\end{enumerate}

If a builder's repository still fails final verification after bounded repair, all Stage~2 trials for that family remain in the \textbf{\texttt{Future Pass@20}} denominator as unexecuted failures, preventing builders from inflating downstream pass rates by failing early.
Both tax metrics restrict comparison to $\mathcal{P}_b$, capturing relative cost conditional on paired success.

%% file: sections/04_experiments.tex
\section{Experiments}
\label{sec:experiments}
\subsection{Experimental Setup}
\label{sec:setup}

We evaluate 13 builder models across all 30 task families (Table~\ref{tab:main}), using a fixed maintainer panel of \textsc{DeepSeek-V4.1-Flash-1017} and \textsc{GLM-5.3-Flash}.
Both maintainers solve the same 150 future tasks under a 20-turn cap on each candidate repository and its paired \refrepo{} control.
In the main evaluation, construction, repair, and maintenance runs execute in the Codex harness (version 0.172.0), where one turn corresponds to a single assistant generation.
For each trial, we sum the input and output tokens reported by the model provider.
We measure structural burden on snapshots before repair ($A_{41}$), whereas Stage~2 maintenance starts from snapshots that pass final acceptance, including those passing after bounded repair.
In total, we score 3,900 candidate maintenance trials ($13 \times 30 \times 5 \times 2$). The 10 trials from the single repository that still fails after bounded repair remain in the denominator as unexecuted failures (Appendix~\ref{app:turn_usage}).
Appendix~\ref{app:runtime} details the \hyperref[app:setup]{runtime limits} and the \hyperref[app:prompts]{prompts used for construction, repair, and maintenance}.

\subsection{Main Results}
\label{sec:main_results}

\begin{table*}[t]
\centering
\small
\setlength{\tabcolsep}{5pt}
\begingroup\footnotesize\setlength{\tabcolsep}{1.0pt}
\begin{tabular*}{\textwidth}{@{\extracolsep{\fill}}lccccr@{}}
\toprule
 & \multicolumn{2}{c}{\textbf{Primary}} & \multicolumn{3}{c}{\textbf{Diagnostics}} \\
\cmidrule(lr){2-3}\cmidrule(lr){4-6}
{\fontsize{8}{9.6}\selectfont\textbf{Builder}} & {\fontsize{8}{9.6}\selectfont\textbf{\texttt{Future Pass@20}} $\uparrow$} & {\fontsize{8}{9.6}\selectfont\textbf{\texttt{Token Tax}} $\downarrow$} & {\fontsize{8}{9.6}\selectfont\textbf{\texttt{Round41 Pass}} $\uparrow$} & {\fontsize{8}{9.6}\selectfont\textbf{\texttt{Structural Burden}} $\downarrow$} & {\fontsize{8}{9.6}\selectfont\textbf{\texttt{Turn Tax}} $\downarrow$} \\
\midrule
\refrepo{} (shared) & 93.3\% & 1.000\texttimes{} & n/a & 1.000 & 1.000\texttimes{} \\
\midrule
\textsc{SubQ-Savant-1.4}~{\scriptsize\citep{subq2026savant}} & \textbf{76.0\%} & 1.193\texttimes{} & \underline{29/30} & 1.843 & \textbf{1.000\texttimes{}} \\
\textsc{Gemini-4-Hydrogen}~{\scriptsize\citep{google2026hydrogen}} & \textbf{76.0\%} & 1.337\texttimes{} & \textbf{30/30} & 2.554 & 1.083\texttimes{} \\
\textsc{Hy4-Flash}~{\scriptsize\citep{tencent2026hy4flash}} & \underline{74.7\%} & 1.235\texttimes{} & \textbf{30/30} & 1.846 & 1.083\texttimes{} \\
\textsc{GPT-6.2-Sol}~{\scriptsize\citep{openai2026gpt62sol}} & 72.0\% & \textbf{1.089\texttimes{}} & \textbf{30/30} & \textbf{1.216} & \textbf{1.000\texttimes{}} \\
\textsc{MiniMax-M4}~{\scriptsize\citep{minimax2026m4}} & 69.3\% & 1.393\texttimes{} & 23/30 & 2.303 & 1.125\texttimes{} \\
\textsc{DeepSeek-V4.1-Flash-1017}~{\scriptsize\citep{deepseek2026v41flash1017}} & 69.0\% & 1.151\texttimes{} & \underline{29/30} & 1.711 & \textbf{1.000\texttimes{}} \\
\textsc{ERNIE-5.5-Flash-Preview}~{\scriptsize\citep{baidu2026ernie55flashpreview}} & 67.3\% & 1.149\texttimes{} & \underline{29/30} & 1.643 & \underline{1.054\texttimes{}} \\
\textsc{Step-5}~{\scriptsize\citep{stepfun2026step5}} & 66.0\% & \underline{1.092\texttimes{}} & 23/30 & \underline{1.460} & \textbf{1.000\texttimes{}} \\
\textsc{Grok-4.7}~{\scriptsize\citep{xai2026grok47}} & 65.3\% & 1.505\texttimes{} & \textbf{30/30} & 2.471 & 1.143\texttimes{} \\
\textsc{GLM-5.3-Flash}~{\scriptsize\citep{zai2026glm53flash}} & 62.0\% & 1.132\texttimes{} & 28/30 & 1.515 & \textbf{1.000\texttimes{}} \\
\textsc{MiMo-V2.6-Flash}~{\scriptsize\citep{xiaomi2026mimov26flash}} & 60.0\% & 1.220\texttimes{} & \textbf{30/30} & 2.171 & 1.111\texttimes{} \\
\textsc{Xing4.1-Preview}~{\scriptsize\citep{teleai2026xing41preview}} & 57.3\% & 1.218\texttimes{} & 28/30 & 1.815 & 1.072\texttimes{} \\
\textsc{Qwen3.8-Flash}~{\scriptsize\citep{alibaba2026qwen38flash}} & 50.3\% & 1.950\texttimes{} & 27/30 & 2.800 & 1.333\texttimes{} \\
\bottomrule
\end{tabular*}
\endgroup
\caption{Primary and diagnostic results for all 13 builders across 30 task families (metrics defined in Section~\ref{sec:metrics}). \textbf{Bold} and \underline{underline} mark the best and second distinct values among builders; $\uparrow$/$\downarrow$ indicate whether higher or lower is better.}
\label{tab:main}
\end{table*}

For primary metrics, on \textbf{\texttt{Future Pass@20}}, repositories from all 13 builders fall well below \refrepo{} (93.3\%; Table~\ref{tab:main}).
\textsc{SubQ-Savant-1.4} and \textsc{Gemini-4-Hydrogen} tie for first at 76.0\%, followed by \textsc{Hy4-Flash} at 74.7\%, while \textsc{Qwen3.8-Flash} ranks lowest at 50.3\%.
On paired successful edits, \textbf{\texttt{Token Tax}} ranges from $1.09\times$ for \textsc{GPT-6.2-Sol} to $1.95\times$ for \textsc{Qwen3.8-Flash}.
Across builders, \textbf{\texttt{Future Pass@20}} and \textbf{\texttt{Token Tax}} correlate only weakly (Spearman $\rho = -0.14$; Appendix Table~\ref{tab:diag}c): \textsc{Hy4-Flash} and \textsc{MiniMax-M4} rank third and fifth on \textbf{\texttt{Future Pass@20}} yet ninth and eleventh on \textbf{\texttt{Token Tax}} ($1.23\times$ and $1.39\times$), confirming that maintenance success and edit cost capture distinct dimensions.

Turning to the diagnostic metrics, \textbf{\texttt{Round41 Pass}} does not predict downstream maintainability: \textsc{GPT-6.2-Sol}, \textsc{Hy4-Flash}, and \textsc{MiMo-V2.6-Flash} all achieve 30/30, yet \textsc{MiMo-V2.6-Flash} drops to 60.0\% on \textbf{\texttt{Future Pass@20}}, below \textsc{MiniMax-M4} (69.3\%), which passes only 23/30 before repair.
On \textbf{\texttt{Structural Burden}}, every builder exceeds \refrepo{}, ranging from 1.22 for \textsc{GPT-6.2-Sol} to 2.80 for \textsc{Qwen3.8-Flash}.
Finally, \textbf{\texttt{Turn Tax}} spans a narrower range than \textbf{\texttt{Token Tax}}, from $1.00\times$ across five builders to $1.33\times$ for \textsc{Qwen3.8-Flash}, showing that maintenance cost appears more strongly in token volume than in turn count.
Appendix~\ref{app:extended} reports \hyperref[app:catalog]{results for individual families} and \hyperref[app:trajectory]{structural burden over the course of construction}.

\begin{figure}[t]
\centering
\includegraphics[width=\columnwidth]{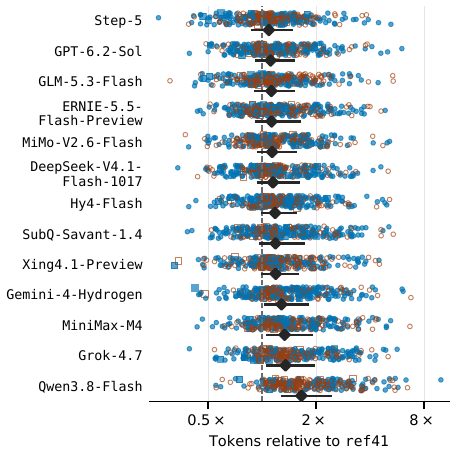}
\caption{Token use relative to \refrepo{}. Filled/hollow markers denote candidate pass/fail, and circles/squares denote \refrepo{} pass/fail. Bars show the interquartile range, diamonds the median, and the dashed line parity ($1.0\times$).}
\label{fig:maintenance_cost}
\end{figure}

Figure~\ref{fig:maintenance_cost} extends the token comparison to include failed trials.
Across all executed trials, the median ratio for \textsc{Qwen3.8-Flash} drops from $1.95\times$ on paired successes to $1.65\times$ overall.
Including failures thus lowers apparent token cost without indicating efficient maintenance, confirming why \textbf{\texttt{Token Tax}} conditions on paired successes.

\subsection{Structural Burden and Failure Analysis}
\label{sec:diagnostics}

\begin{figure}[!t]
\centering
\includegraphics[width=\columnwidth]{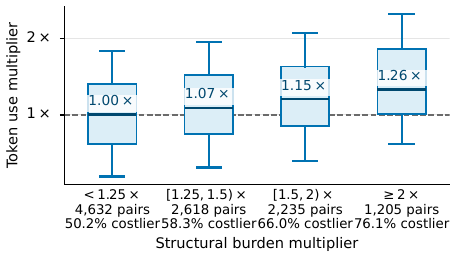}
\caption{Pairwise token ratios across paired successes on the same task and maintainer (higher over lower burden). Boxes show quartiles, whiskers span the 10th--90th percentiles, and ``costlier'' marks the share above $1\times$.}
\label{fig:burden_token}
\end{figure}

\paragraph{Structural burden and edit cost.}
Across the 13 builders, higher structural burden is associated with higher token cost on successful edits (Figure~\ref{fig:burden_token}).
Within the same future task and maintainer, structural burden correlates positively with the token ratio relative to \refrepo{} ($\rho=0.261$), whereas its association with binary maintenance success is weaker ($\rho=-0.044$).
When grouping builder pairs on the same task and maintainer by their structural burden ratio (from $<1.25\times$ to $\ge 2\times$ in Figure~\ref{fig:burden_token}), median token ratios rise monotonically ($1.00\times$, $1.07\times$, $1.15\times$, and $1.26\times$), with the repository carrying higher burden costing more in 50.2\%, 58.3\%, 66.0\%, and 76.1\% of pairs.
This positive association persists when omitting any single builder ($\rho=0.230$ to $0.275$; Appendix Table~\ref{tab:burden_sensitivity}) and holds similarly for input and total tokens across both maintainers (Appendix Table~\ref{tab:diag}).

\paragraph{Downstream failure modes.}
Across the 1,294 executed maintenance failures on candidate repositories, contract violations account for 82.8\%, far ahead of regressions (8.9\%) and syntax or build errors (5.7\%; Table~\ref{tab:failure_attribution}).
Appendix~\ref{app:failure_analysis} gives the \hyperref[app:failure_protocol]{primary failure labeling protocol} and \hyperref[app:failure_breakdown]{annotation coverage}.
Although 73.6\% of executed failures use all 20 turns, hitting the turn limit reflects how a trial stops, not why its patch fails: 43.1\% of passing trials also reach the limit, and failures due solely to the turn budget are rare (0.9\%).
For example, on a \hyperref[app:case_mt04]{paired \texttt{mt04} header stripping task}, the same maintainer passes in 14 turns on the single module build from \textsc{ERNIE-5.5-Flash-Preview} ($B/B(\refrepo{})=1.58$), but spends 20 turns and $2.03\times$ as many input tokens on the cyclic three file build from \textsc{MiniMax-M4} ($B/B(\refrepo{})=2.10$), mutating a cloned header copy while leaving \texttt{response.headers} unstripped (Appendix~\ref{app:case_studies}).

\begin{table}[!t]
    \centering
    \small
    \begin{tabular*}{\columnwidth}{@{\extracolsep{\fill}}lrr@{}}
    \toprule
    \textbf{Primary failure label} & \textbf{Count} & \textbf{Share} \\
    \midrule
Contract violation & 1071 & 82.8\% \\
Regression & 115 & 8.9\% \\
Syntax/build & 74 & 5.7\% \\
Missing entry point & 16 & 1.2\% \\
Budget-only unfinished & 12 & 0.9\% \\
Indeterminate & 5 & 0.4\% \\
Annotation error & 1 & 0.1\% \\
Other & 0 & 0.0\% \\
\midrule
\textbf{Total} & \textbf{1,294} & \textbf{100.0\%} \\
    \bottomrule
    \end{tabular*}
    \caption{Primary failure labels across the 1,294 executed maintenance failures on candidate repositories, excluding \refrepo{} control failures and unexecuted trials from repositories failing Stage~1 repair (annotation coverage in Appendix~\ref{app:failure_breakdown}).}
    \label{tab:failure_attribution}
    \end{table}

\subsection{Sensitivity Checks and Refactoring Intervention}
\label{sec:intervention}

\paragraph{Robustness across maintainers, turn budgets, and harnesses.}
Across the 13 builders, \textsc{DeepSeek-V4.1-Flash-1017} and \textsc{GLM-5.3-Flash} pass 1,475/1,950 (75.6\%) and 1,121/1,950 (57.5\%) of candidate maintenance trials, and 150/150 and 130/150 on \refrepo{}, respectively.
Candidate outcomes vary across builders on 104 and 131 of the 150 future tasks (and on 97 under both maintainers), while builder rankings on \textbf{\texttt{Future Pass@20}} agree closely across the two maintainers ($\rho = 0.914$; Appendix~\ref{app:shared_diagnostics}).
To test sensitivity to the 20-turn cap, we retry the executed failures from the \textsc{Qwen3.8-Flash} and \textsc{Grok-4.7} baselines at 30 and 40 turns, raising cumulative maintenance success from 50.3\% to 65.3\% and 71.0\% for \textsc{Qwen3.8-Flash}, and from 65.3\% to 75.3\% and 79.0\% for \textsc{Grok-4.7}.
Even at 40 turns, most failures remain unresolved for both tested builders, while \textbf{\texttt{Token Tax}} rises for both (Appendix Table~\ref{tab:cap_sensitivity}).
Finally, we compare three Stage~1 builder harnesses for \textsc{Qwen3.8-Flash}, \textsc{MiniMax-M4}, \textsc{SubQ-Savant-1.4}, and \textsc{GPT-6.2-Sol}. The custom shell yields the lowest \textbf{\texttt{Future Pass@20}} for all four, and the highest \textbf{\texttt{Token Tax}} and \textbf{\texttt{Turn Tax}} for the first three; for GPT, these costs are highest under Claude Code. The highest \textbf{\texttt{Future Pass@20}} occurs under Claude Code for \textsc{Qwen3.8-Flash} and under Codex for the other three, while \textbf{\texttt{Structural Burden}} is lower under Claude Code for the first three and under Codex for GPT. The GPT Claude Code and shell rows also differ from the GPT Codex baseline in DeepSeek model ID, so those comparisons are descriptive rather than harness-only (Appendix~\ref{app:cross_harness}).

\paragraph{Periodic refactoring.}
We evaluate \textsc{Qwen3.8-Flash}, \textsc{MiniMax-M4}, \textsc{SubQ-Savant-1.4}, and \textsc{GPT-6.2-Sol} across all 30 families with and without a periodic refactoring reminder during Stage~1 construction (Table~\ref{tab:intervention}).
With periodic refactoring, \textbf{\texttt{Round41 Pass}} improves or holds steady for all four builders, while mean \textbf{\texttt{Structural Burden}} drops for three builders but rises for \textsc{GPT-6.2-Sol}, and Stage~1 build tokens vary across models.
Downstream outcomes diverge across builders: \textbf{\texttt{Future Pass@20}} rises for \textsc{Qwen3.8-Flash} and \textsc{SubQ-Savant-1.4} with little change in \textbf{\texttt{Token Tax}} or \textbf{\texttt{Turn Tax}}, whereas it falls for \textsc{MiniMax-M4} (with both tax metrics rising) and drops for \textsc{GPT-6.2-Sol} from 72.0\% to 65.0\% alongside a sharp increase in \textbf{\texttt{Token Tax}} ($1.09\times$ to $1.42\times$).
Overall, periodic refactoring reminders produce inconsistent gains and can degrade downstream maintainability on already compact builds.
Appendix~\ref{app:intervention_results} reports \hyperref[app:refactor_outcomes]{how often refactoring improves outcomes across families} and \hyperref[app:refactor_code]{examples of the resulting code changes}.

\begin{table*}[t]
\centering
\scriptsize
\setlength{\tabcolsep}{1.5pt}
\begin{tabular*}{\textwidth}{@{\extracolsep{\fill}}lrrrrrr@{}}
\toprule
\textbf{Configuration} & \textbf{\texttt{Future Pass@20}} $\uparrow$ & \textbf{\texttt{Token Tax}} $\downarrow$ & \textbf{\texttt{Round41 Pass}} $\uparrow$ & \textbf{\texttt{Structural Burden}} $\downarrow$ & \textbf{\texttt{Turn Tax}} $\downarrow$ & \textbf{Build ratio} \\
\midrule
\textsc{Qwen3.8-Flash} baseline & 50.3\% & 1.950\texttimes{} & 27/30 & 2.800 & 1.333\texttimes{} & --- \\
\textsc{Qwen3.8-Flash} refactoring & 59.3\% & 1.922\texttimes{} & 30/30 & 1.967 & 1.390\texttimes{} & $0.94\times$ \\
\midrule
\textsc{MiniMax-M4} baseline & 69.3\% & 1.393\texttimes{} & 23/30 & 2.303 & 1.125\texttimes{} & --- \\
\textsc{MiniMax-M4} refactoring & 62.0\% & 1.794\texttimes{} & 30/30 & 2.105 & 1.401\texttimes{} & $1.54\times$ \\
\midrule
\textsc{SubQ-Savant-1.4} baseline & 76.0\% & 1.193\texttimes{} & 29/30 & 1.843 & 1.000\texttimes{} & --- \\
\textsc{SubQ-Savant-1.4} refactoring & 76.7\% & 1.223\texttimes{} & 29/30 & 1.614 & 1.000\texttimes{} & $1.02\times$ \\
\midrule
\textsc{GPT-6.2-Sol} baseline & 72.0\% & 1.089\texttimes{} & 30/30 & 1.216 & 1.000\texttimes{} & --- \\
\textsc{GPT-6.2-Sol} refactoring & 65.0\% & 1.421\texttimes{} & 30/30 & 1.396 & 1.000\texttimes{} & $1.69\times$ \\
\bottomrule
\end{tabular*}
\caption{Periodic Stage~1 refactoring across four models and 30 families each. GPT-6.2-Sol Pass@20 counts 195/300, including one inconclusive trial in the denominator. The GPT Codex baseline and shared \refrepo{} controls use \texttt{tokenhub/deepseek-v4-flash-0731}, whereas GPT treatment uses \texttt{deepseek/deepseek-v4.1-flash-1017}; the treatment contrast therefore also differs in DeepSeek model ID. \textbf{\texttt{Token Tax}} and \textbf{\texttt{Turn Tax}} are medians over paired successes with \refrepo{} controls. Build ratio divides treatment build tokens by baseline build tokens.}
\label{tab:intervention}
\end{table*}

\section{Discussion}
\label{sec:discussion}

\paragraph{Verification against public tests incentivizes structural debt.}
When a builder advances through 41 cumulative rounds guided solely by public prefix tests $T^{\text{pub}}_{1..r}$, every builder finishes with higher structural burden than \refrepo{} ($B/B(\refrepo{})$ from 1.22 to 2.80; Table~\ref{tab:main}), and 12 of the 13 exhibit both higher local control flow complexity ($L$) and higher code duplication ($D$) than the reference (Appendix Table~\ref{tab:components}).
When each round checks only whether current tests pass, adding new branches or duplicating code passes verification just as well as a clean implementation, whereas reorganizing existing code risks breaking earlier features without improving the test outcome.
This incentive gap reflects a broader tension in current coding agent training, including reinforcement learning from verifiable rewards (RLVR): optimizing primarily for passing tests over short horizons may favor locally expedient edits over durable structure.

\paragraph{Structural debt limits correctness, not just efficiency.}
Although \bench{} measures maintenance pass rate and edit cost separately, poor maintainability is not merely an efficiency tax: in practice, it directly limits downstream correctness.
First, most maintenance failures on candidate repositories are contract violations, indicating that degraded structure coincides with maintainers failing to satisfy behavioral contracts across the codebase.
Second, extra compute does not buy correctness back: doubling the turn budget still leaves over half of the retried failures unresolved on both \textsc{Qwen3.8-Flash} and \textsc{Grok-4.7} while further inflating \textbf{\texttt{Token Tax}}.
Third, periodic refactoring shifts downstream correctness in both directions: on two builders it raises \textbf{\texttt{Future Pass@20}} with little change in \textbf{\texttt{Token Tax}}, whereas on the other two it lowers \textbf{\texttt{Future Pass@20}} alongside higher \textbf{\texttt{Token Tax}}.
These divergent outcomes show that Stage~1 structural edits directly affect downstream correctness, yet periodic reminders alone remain too unreliable to close the gap to \refrepo{}.

\paragraph{Static burden and token counts provide complementary, partial signals.}
Because structural debt affects both modification cost and downstream correctness, no single static measure or aggregate statistic tells the whole story.
First, \textbf{\texttt{Structural Burden}} is only a rough cost signal and cannot replace dynamic maintenance tests: its correlation with \textbf{\texttt{Token Tax}} appears far stronger across builder averages ($\rho=0.973$; Appendix Table~\ref{tab:diag}c) than within the same task and maintainer ($\rho=0.261$), and neither correlation proves causation or predicts which contract a patch will break.
Second, token counts measure cumulative cost without indicating correctness or step overhead: input tokens account for 98.1\% of excess tokens over \refrepo{} (Appendix~\ref{app:clustered}), showing that extra cost stems from larger inputs across turns, yet raw token volume alone can make failed trials look cheaper (Figure~\ref{fig:maintenance_cost}) and does not separate heavier inputs per turn from extra interaction steps.
We therefore report \textbf{\texttt{Structural Burden}} alongside \textbf{\texttt{Future Pass@20}} and \textbf{\texttt{Token Tax}} as complementary signals.

%% file: sections/05_conclusion.tex
\section{Conclusion}
\label{sec:conclusion}

We introduced \bench{}, a two-stage benchmark that evaluates repository maintainability by decoupling construction from independent maintenance under a fixed budget with paired \refrepo{} controls.
Across 30 task families in four languages, \bench{} measures budgeted maintenance success (\textbf{\texttt{Future Pass@20}}) and relative edit cost (\textbf{\texttt{Token Tax}}), alongside build, structural, and turn diagnostics.
Evaluating 13 builder models shows that all repositories fall well below \refrepo{} on \textbf{\texttt{Future Pass@20}} (50.3\% to 76.0\% vs.\ 93.3\%) while incurring $1.09\times$ to $1.95\times$ \textbf{\texttt{Token Tax}}.
Moreover, passing Stage~1 tests does not guarantee downstream maintainability, higher structural burden tracks higher edit cost, contract violations account for most failures, and neither allowing up to 40 turns nor periodic refactoring closes the gap to \refrepo{}.
Together, these results show that passing immediate tests does not prevent coding agents from building \textit{spaghetti repositories}, establishing maintainability as a distinct, measurable dimension of coding agent evaluation beyond task completion, providing a concrete foundation for evaluating and developing agents capable of sustainable software evolution.

Our findings point to three directions for future work.
First, extending maintainability evaluation to larger repositories that exceed a single context window, alongside human assessments of readability, security, and runtime performance, will test how structural debt scales in broader engineering settings.
Second, controlled structural interventions could clarify which architectural choices most strongly affect downstream contract reliability and maintenance cost.
Finally, training coding agents for durable maintainability remains largely open: given the limits of periodic refactoring reminders, incorporating downstream maintenance verification into training rewards offers a natural next step beyond optimizing solely for current tests.

%% file: sections/06_limitations_ethics.tex
\section*{Limitations}

\begin{itemize}
    \item \textbf{Benchmark scope and scale.}
    The 30 task families are compact projects relying only on standard libraries (26 in Python), so findings may not generalize to larger systems, external dependency ecosystems, or other languages.
    Moreover, \bench{} evaluates maintainability for coding agents through budgeted modifiability and interaction cost, omitting human assessments of readability, security, and runtime performance.

    \item \textbf{Evaluation setup and generalization.}
    The main evaluation fixes a single harness (Codex), one sample per trial, a 20-turn cap, and two maintainers, leaving sampling variance and broader harness or maintainer generalization untested.
    The higher turn limits are evaluated on \textsc{Qwen3.8-Flash} and \textsc{Grok-4.7}, while the periodic refactoring and Stage~1 harness comparisons cover \textsc{Qwen3.8-Flash}, \textsc{MiniMax-M4}, \textsc{SubQ-Savant-1.4}, and \textsc{GPT-6.2-Sol}.

    \item \textbf{Metric conditioning and causal scope.}
    \textbf{\texttt{Token Tax}} and \textbf{\texttt{Turn Tax}} condition on paired successes, excluding failed trials from the headline ratios (examined separately in Figure~\ref{fig:maintenance_cost}).
    Associations between structural burden and edit cost are observational, and our burden analyses cover only trials whose Stage~2 starting snapshot matches the snapshot measured before repair.
    Similarly, the periodic refactoring study does not isolate which specific code changes account for its gains.
\end{itemize}

%% file: sections/07_appendix.tex
\section{Extended Related Work and Comparison}
\label{app:related}

Table~\ref{tab:related} expands Section~\ref{sec:related} by comparing benchmarks and empirical studies across evaluation unit, starting code, task sequence, independent maintenance, held-out futures, and cost measurement, including additional single-issue and cross-file completion suites such as SWE-bench+~\citep{aleithan2024swebenchplus}, RepoBench~\citep{liu2024repobench}, and CrossCodeEval~\citep{ding2023crosscodeeval}.
Below, we detail the methodological differences between \bench{} and the three groups of studies most closely related to our design.
\begin{table*}[t]
\centering
\scriptsize
\setlength{\tabcolsep}{3pt}
\begin{tabular}{@{}>{\raggedright\arraybackslash}p{3.5cm}>{\raggedright\arraybackslash}p{2.0cm}>{\raggedright\arraybackslash}p{2.0cm}p{0.95cm}p{1.1cm}p{1.7cm}p{1.5cm}p{1.6cm}@{}}
\toprule
\textbf{Benchmark / study} & \textbf{Evaluation unit} & \textbf{Starting code} & \textbf{From zero} & \textbf{Task~\newline~sequence} & \textbf{Independent~\newline~maint.} & \textbf{Held-out~\newline~futures} & \textbf{Cost~\newline~comparison} \\
\midrule
SWE-bench\newline\citep{jimenez2024swebench} & Single issue & Human repo & No & 1 & No & No & No \\
SWE-bench Verified\newline\citep{openai2024swebenchverified} & Single issue & Human repo & No & 1 & No & No & No \\
SWE-bench Pro\newline\citep{deng2025swebenchpro} & Extended issue & Human repo & No & 1 & No & No & No \\
SWE-bench+\newline\citep{aleithan2024swebenchplus} & Single issue & Human repo & No & 1 & No & No & No \\
SWE-bench Live\newline\citep{zhang2025swebenchlive} & Single issue & Human repo & No & 1 & No & No & No \\
Multi-SWE-bench\newline\citep{zan2025multiswebench} & Multilingual issue resolution & Human repo & No & 1 & No & No & No \\
SWE-rebench\newline\citep{badertdinov2025swerebench} & Task collection & Human repo & No & 1 & No & No & No \\
SWE-Gym\newline\citep{pan2024swegym} & Training environment & Human repo & No & 1 & No & No & No \\
SWE-smith\newline\citep{yang2025swesmith} & Synthetic repair task & Human repo & No & 1 & No & No & No \\
RepoBench\newline\citep{liu2024repobench} & Cross-file completion & Human repo & No & 1 & No & No & No \\
CrossCodeEval\newline\citep{ding2023crosscodeeval} & Cross-file completion & Human repo & No & 1 & No & No & No \\
\midrule
Commit0\newline\citep{zhao2024commit0} & Library reconstruction & API specification & Yes & 1 & No & No & No \\
CodePlan\newline\citep{bairi2023codeplan} & Repo-level planning & Human repo & No & 1 & No & No & No \\
AppWorld\newline\citep{trivedi2024appworld} & Interactive apps & Synthetic apps & No & 1 & No & No & No \\
InterCode\newline\citep{yang2023intercode} & Interactive coding & Task environment & No & 1 & No & No & No \\
MINT\newline\citep{wang2024mint} & Tool use and feedback & Task prompt & No & 1 & No & No & No \\
\midrule
SWE-EVO\newline\citep{le2025sweevo} & Release-level evolution & Human repo & No & 1 & No & No & No \\
SWE-CI\newline\citep{chen2026sweci} & CI maintenance sequence & Human repo & No & Multi & No & No & No \\
SlopCodeBench\newline\citep{orlanski2026slop} & Iterative development & Empty workspace & Yes & 3--8 & No & No & No \\
RefactorBench\newline\citep{gautam2025refactorb} & Stateful refactoring & Human repo & No & Can compose & No & No & No \\
\textsc{EvoCode-Bench}\newline\citep{shen2026evocodebench} & Stateful development & Varies by task & Some & 5--15 & No & No & No \\
EvoClaw\newline\citep{deng2026evoclaw} & Milestone stream & Pinned human repository & No & Multi (9--23/repo) & No & No & Cost and output tokens \\
\midrule
CodeHealth study\newline\citep{heander2026codehealth} & Agentic code review & 465 agent PRs & No & 1 & No & No & Review tokens \\
CABRA\newline\citep{balepur2026cabra} & Code comprehension & Synthetic code & No & 1 & No & No & Tool calls \\
CodeThread\newline\citep{patel2026maintainable} & Dependent issue pair & Human repo with stubs & No & 2 & No & No & No \\
SWE-Maintain\newline\citep{pan2026maintenance} & Historical replay & Human Python repo & No & 3 & No & No & Paired effort \\
Needle in the Repo\newline\citep{zhu2026nitr} & Maintainability probe & Curated C++ starter repo & No & 1 or multi-step & No & No & No \\
FlowPlan\newline\citep{sepidband2026flowplan} & Issue repair method & Human repo & No & 1 & No & No & Tokens vs.\ vanilla agent \\
\midrule
WideSWE\newline\citep{wang2026wideswe} & Cross-repository task & Pinned human repositories & No & 1 & No & No & No \\
REAP/Harvest\newline\citep{jha2026reap} & Production session task & Production monorepo & No & 1 & No & No & No \\
SWE-Hub\newline\citep{zeng2026swehub} & Repair, regression, construction & Repo snapshots; hollowed skeleton & No & 1 & No & No & No \\
\midrule
\textbf{\bench{} (Ours)}\newline Section~\ref{sec:benchmark} & Build then maintain & Empty $R_0$ & Yes & 41 cumulative rounds & Yes & 5 per family & Paired, 20 turns \\
\bottomrule
\end{tabular}
\caption{Comparison of benchmark and study designs. The task sequence counts requirements or maintenance events, not tool turns within a task. From zero means the builder does not inherit product code. Independent maintenance uses a fresh session and a fixed maintainer panel across builders. Held-out futures are new tasks evaluated separately after construction, not successive rounds or a replay of a historical next event.}
\label{tab:related}
\end{table*}

\subsection{Comparison with Stateful Evolution Benchmarks}
\label{app:stateful_comparison}
Prior multi-round benchmarks differ primarily in what state carries forward across steps and whether the same agent remains in the loop.
SWE-EVO starts from a prerelease human snapshot to evaluate a release-level change, while SWE-CI starts from a historical commit and uses an architect role to convert remaining test failures into incremental requests for a programmer, weighting later iterations more heavily in its EvoScore~\citep{le2025sweevo,chen2026sweci}.
Scaling human-repository evaluation further, WideSWE spans coordinated bug fixes and features across linked ecosystem repositories~\citep{wang2026wideswe}, whereas EvoClaw (SWE-Milestone) reconstructs milestone DAGs from commit logs to evaluate agents on continuous milestone streams~\citep{deng2026evoclaw}.
SlopCodeBench starts from an empty workspace and carries only the agent's files across checkpoints, tracking verbosity and complexity concentration as the same agent extends its own code~\citep{orlanski2026slop}.
\textsc{EvoCode-Bench} compares continuing from an agent's accumulated workspace and conversation session against solving a round from the preceding reference state, terminating a persistent run at the first failed cumulative verifier~\citep{shen2026evocodebench}.

By contrast, \bench{} hands the frozen snapshot to independent maintainers in fresh sessions without builder history, scoring each held-out task separately against a paired \refrepo{} control.

\subsection{Comparison with Maintainability and Effort Studies}
\label{app:effort_comparison}
Recent empirical studies investigate how code quality and comprehension effort affect downstream agent performance, but they operate on inherited human repositories or fixed review pipelines.
CodeThread removes selected function bodies from existing repositories, asks an agent to restore them so that existing tests pass without solving a follow-on issue, and then evaluates the same agent on that issue against the human baseline~\citep{patel2026maintainable}; differences in input validation and error handling separate failure cases better than most static metrics.
SWE-Maintain replays three-event developer and agent histories on Python repositories and compares token and request counts on paired successes, finding that downstream drops stem largely from inherited test failures, not from clean starting states~\citep{pan2026maintenance}.
In both settings, agent code is embedded within or replayed on inherited human codebases, whereas \bench{} delegates the entire repository architecture to the builder and evaluates fresh maintenance trials under a fixed turn budget.
Complementing these maintenance studies, the CodeHealth study links higher code health to lower token use in agentic pull-request review, though controlling for file size absorbs the association~\citep{heander2026codehealth}.
CABRA varies code-understanding demands in synthetic tasks and finds that reading and analysis tool calls predict SWE-bench Verified resolution better than lines edited~\citep{balepur2026cabra}.
Needle in the Repo (NITR) probes maintainability more directly by pairing functional tests with per-dimension structural oracles on controlled multi-file codebases~\citep{zhu2026nitr}.
On the agent side of edit cost, FlowPlan guides localization and verification with per-function flow graphs to reduce token consumption without lowering resolution rates~\citep{sepidband2026flowplan}.

Because neither review tokens nor tool calls directly measure whether a repository can be extended under a budget, \bench{} treats static burden as an observational diagnostic and reports it alongside budgeted maintenance success and paired edit cost.

\subsection{Comparison with Production-Derived Corpora and Task Factories}
\label{app:production_corpora}
Production-derived corpora and task factories target task realism and scale instead of repository quality.
ProdCodeBench, whose current version presents the REAP curation pipeline and its Harvest benchmark, builds tasks from real developer-agent sessions in a production monorepo, verifies each change against fail-to-pass tests retrieved from production, and adds LLM-based task classification, agentic test-relevance validation, and multi-run stability checks; solve rates range from 42.9\% to 58.2\% across five frontier models~\citep{jha2026reap}.
SWE-Hub is a production system, not a single benchmark: it converts repository snapshots into reproducible multi-language container environments, synthesizes localized bug-fix instances and system-level regressions at scale, and translates natural-language requirements into repository-scale build-a-repo tasks~\citep{zeng2026swehub}.
\bench{} shares the build-a-repo scope of SWE-Hub's SWE-Architect component and the executable-verification discipline of ProdCodeBench, but its 30 families follow fixed 41-round specifications with a per-family reference repository, so builders and maintainers are compared on identical contracts, not on sampled production traffic.

\section{Task Suite: Construction, Schema, and Qualification}
\label{app:schema}

\subsection{Construction of the 41 Build Rounds}
\label{app:construction}

\paragraph{Per-family specification design.}
Before writing instructions or tests, we fix a design plan for each family that defines its target feature slice, explicitly excluded components, the 41 incremental build rounds, and the five future tasks.
Each build round specifies one primary behavioral addition, along with observable examples, error handling, and boundary conditions grounded in the upstream project.
Three authoring rules govern the sequence: rounds are never padded to reach 41; each round introduces one main capability (along with its invariants and edge cases); and every requirement must be self-contained so an engineer can implement and test the change without seeing the reference code.
Upstream repositories serve only as behavioral references and are never copied into the workspace, ensuring that no family inherits production code at $R_0$.

\paragraph{Empty start state and reference prefixes.}
Each family starts from a minimal scaffold containing only package metadata, the test harness, and an empty importable package.
Before Round~1, an initial check verifies that the test runner works and that no target functionality exists yet.
Each round provides one instruction and one public test file, written to fail cleanly on missing features instead of crashing with import errors.
At Round~41, the acceptance suite combines all 41 public tests with a final contract test and runs outside the agent's workspace.
For every family, we also maintain 41 private reference implementations (one per round) strictly for offline evaluation.

\paragraph{Reference implementation protocol.}
For each family, a dedicated script generates all 41 reference snapshots from $R_0$ by pruning feature blocks beyond round $r$, yielding a complete, importable implementation of rounds $1$ through $r$ with no hardcoded round flags, unreachable future APIs, or shortcuts tailored to individual tests.
The script uses only task specifications and test suites (never builder outputs, execution logs, or upstream code) and records provenance metadata for each snapshot.
All 30 \refrepo{} references and 150 future tasks pass offline verification independently of evaluated models. Any round whose public test already passes on the preceding snapshot is flagged as redundant instead of introducing artificial defects.

\paragraph{Sibling futures.}
The five future tasks for each family are written only after the 41 build rounds are finalized.
Instead of forming a sequential chain (rounds 42 to 46), they are independent maintenance tasks branching from the same Round~41 codebase.
Each task pairs a standalone instruction with a hidden test suite that runs only after the maintainer finishes, along with a private reference solution implementing that single change on top of the Round~41 reference.
All reference solutions and validation mutants remain strictly private to the evaluator.

\paragraph{Worked example: \texttt{mt07}.}
The \texttt{mt07} family implements a Flux-style query and writing library (\texttt{fluxslice}).
Table~\ref{tab:example_mt07} shows its empty start state, three representative round requirements, and one future task, abridged from the released suite.
By Round~41, the reference implementation spans five modules and 682 source lines (\texttt{parser.py}, \texttt{point.py}, \texttt{tables.py}, \texttt{writer.py}, and \texttt{\_\_init\_\_.py}).
The reference solution for Future~3 updates both \texttt{point.py} and \texttt{tables.py} to validate and forward the \texttt{tags} argument across all three record-to-point entry points.
Because the hidden test also exercises the writer path, a maintainer who patches only one entry point or leaves the original grouping rule unchanged in \texttt{from\_flux\_records} fails the check.

\begin{table*}[t]
\centering
\begin{minipage}{\textwidth}
\begin{lstlisting}[escapeinside={(*@}{@*)}]
[R0] fluxslice/__init__.py
     """Empty importable namespace for mt07."""

[R1] # Round 1: Parse one annotated CSV table
     Add parse_flux_csv(text) returning a TableList for one minimal Flux-style annotated CSV stream with a header and one
     data row. The #datatype, #group, and #default annotation rows must each match the header width. ...
     Errors and side effects: Malformed row width raises ValueError; input text and returned row containers are independent.

[R20] # Round 20: Reduce nullable columns
      Add FluxTable.aggregate(column, operation) for count/sum/min/max/mean, ignoring None/missing values and returning
      defined empty results. ...
      Errors and side effects: Unknown column/operation raises ValueError; incompatible native values raise TypeError; no mutation.

[R41] # Round 41: Close a loopback batching writer
      Exercise WriteApi.close() with the real HTTP transport: close drains one pending batch, marks the writer closed after
      success, and repeated close is idempotent. ...
      Errors and side effects: A failed close leaves the pending batch available and does not claim delivery.

[Future 3] # Future 3 - selectable tag columns in the record-to-point bridge
      Query records reach the writer through three bridge entry points: Point.from_flux_record(record),
      Point.from_flux_records(records) and TableList.to_points(). Today every column that is not result, table or
      underscore-prefixed becomes a tag. This change adds exactly one capability: choosing which columns become tags, with
      the same rule applied by all three entry points.
      - tags=None (the default) keeps (*@\refrepo{}@*) behavior exactly. Otherwise tags is a list or tuple of column labels.
        Only the listed columns become tags ... Tags are inserted in the order of tags. ... Unlisted columns are dropped.
      - from_flux_records merges records into one point by the same series rule as before, but the series is judged by
        measurement, time and the selected tags only.
      - ValueError, raised before any record is converted, when tags is not None and is not a list/tuple ... or when it
        contains a non-str or empty label, a repeated label, or a system column label.
      - Regression scope: ... table transforms, ordinary CSV import and export, and every WriteApi / HttpTransport
        behavior (including write_points fed by to_points) remain exactly as in (*@\refrepo{}@*).
\end{lstlisting}
\end{minipage}
\caption{Worked example for \texttt{mt07}: start state, three of the 41 round requirements, and the Future~3 instruction, abridged from the released task package.}
\label{tab:example_mt07}
\end{table*}

\paragraph{Worked example: \texttt{repair-gomlops}.}
The \texttt{repair-gomlops} family implements a Go model registry and experiment tracker across two internal packages.
Table~\ref{tab:example_gomlops} shows its empty start state, three representative round requirements, and one future task, abridged from the released suite.
Its Round~41 reference spans four source files and 1{,}309 source lines, and each of the 41 public checks runs under \texttt{go test} in the container's Go~1.22 toolchain.
The reference solution for Future~2 edits both packages: a single valid-name rule must hold across three \texttt{registry} entry points and four \texttt{experiment} entry points, and the hidden suite verifies that invalid inputs fail atomically without consuming a version number or a global run identifier, so a patch guarding only one package fails.

\begin{table*}[t]
\centering
\begin{minipage}{\textwidth}
\begin{lstlisting}
[R0] // go.mod
     module repair-gomlops
     go 1.22

     // internal/registry/doc.go
     package registry  // intentionally empty in the R0 scaffold

     // internal/experiment/doc.go
     package experiment  // intentionally empty in the R0 scaffold

[R1] # Round 1: Register and retrieve one model
     Implement the first registry vertical path in `internal/registry`: define exported Model and
     Version records, `NewRegistry(dataDir string) (*Registry, error)`, `RegisterModel(...) error`,
     and `GetModel(name string) (Model, error)`. Persist records under dataDir; unknown names return
     an error. Do not add HTTP, serving, pipeline, or cloud behavior.

[R20] # Round 20: Persist an empty run record
      Add `Tracker.LogRun(experimentName string) (Run, error)`. Append and persist an empty run with
      the next unique global identifier `run_N`; parameters, metrics, and tags start empty and unknown
      experiments return an error.

[R41] # Round 41: Export deterministic registry JSON
      Add `Registry.ExportJSON() ([]byte, error)` returning canonical JSON for all models sorted by
      name, versions descending by number, and normalized map/tag ordering. Equivalent registries
      produce byte-identical read-only exports; empty state exports an empty collection.

[Future 2] # Future 2 - One identifier rule for models, experiments, and keys
      The model registry (rounds 1-18, 41) and experiment tracker (rounds 19-40) currently accept any
      string as an identifier. Add one *valid name* rule enforced by every identifier entry point:
      - Valid iff non-empty, no leading/trailing Unicode whitespace (`strings.TrimSpace`), and no
        control characters (rune < U+0020 or U+007F); internal spaces and non-ASCII runes are valid.
      - Scope: `RegisterModel`, `CreateVersion`, and `UpdateVersionMetrics` in `registry`;
        `CreateExperiment`, `LogRunPayload`, `UpdateRunParameters`, and `ReplaceRunTags` in
        `experiment`. Lookups keep returning published not-found errors. ...
      - Contract: any invalid name returns an error with no state or disk mutation, no consumed
        version number (`CreateVersion`), and no consumed global run ID (`LogRunPayload`). A map or
        patch with one invalid key is rejected as a whole. ...
      - Regression scope: all behavior for valid names, queries, aggregation, exports, and persistence
        remains unchanged.
\end{lstlisting}
\end{minipage}
\caption{Worked example for \texttt{repair-gomlops}: start state, three of the 41 round requirements, and the Future~2 instruction, abridged from the released task package. Unlike the \texttt{pytest}-based Python families, the hidden future verifier runs a \texttt{run.sh} driver that generates a table-driven \texttt{behavior\_test.go} across both packages.}
\label{tab:example_gomlops}
\end{table*}

\subsection{Family Provenance and Statistics}
\label{app:provenance}

Table~\ref{tab:provenance} lists the provenance class, upstream domain, and implementation language for all 30 task families.
For each Round~41 reference implementation (\refrepo{}), it also reports the number of source files, source lines, acceptance test cases, and static burden $B(\refrepo{})$.
Provenance reflects task lineage only: every family starts from an empty scaffold at $R_0$ with no inherited production code.

\begin{table*}[t]
\centering
\scriptsize
\setlength{\tabcolsep}{5pt}
\renewcommand{\arraystretch}{0.92}
\begin{tabular}{@{}llp{5.0cm}lrrrr@{}}
\toprule
\textbf{Family} & \textbf{Source class} & \textbf{Upstream project or domain} & \textbf{Lang} & \textbf{Files} & \textbf{LOC} & \textbf{R41 tests} & \textbf{$B(\refrepo{})$} \\
\midrule
\texttt{mt01} & EvoCode-Bench (GitHub) & Alembic constraint autogeneration & Python & 4 & 373 & 42 & 218.3 \\
\texttt{mt02} & EvoCode-Bench (GitHub) & Alembic SQLite batch migrations & Python & 1 & 345 & 43 & 118.0 \\
\texttt{mt03} & EvoCode-Bench (GitHub) & Tornado asynchronous primitives & Python & 1 & 229 & 41 & 57.9 \\
\texttt{mt04} & EvoCode-Bench (GitHub) & Tornado HTTP handling & Python & 1 & 219 & 41 & 61.5 \\
\texttt{mt05} & EvoCode-Bench (GitHub) & Starlette routing & Python & 2 & 364 & 44 & 150.0 \\
\texttt{mt06} & EvoCode-Bench (GitHub) & Starlette middleware & Python & 1 & 208 & 58 & 58.0 \\
\midrule
\texttt{repair-forgekit} & EvoCode-Bench (Theme) & Bash build tool with C fixtures & Bash+C & 11 & 1332 & 41 & 384.0 \\
\texttt{repair-gomlops} & EvoCode-Bench (Theme) & Go MLOps registry and tracking & Go & 4 & 1309 & 41 & 368.7 \\
\texttt{repair-minicc} & EvoCode-Bench (Theme) & C compiler and stack virtual machine & C & 1 & 1300 & 41 & 495.3 \\
\texttt{sparse-pde} & EvoCode-Bench (Theme) & C sparse PDE library and solver & C & 12 & 1969 & 41 & 797.3 \\
\midrule
\texttt{mt07} & Open-source GitHub & InfluxDB Flux parsing and writing & Python & 5 & 682 & 41 & 308.0 \\
\texttt{mt08} & Open-source GitHub & InfluxDB HTTP API client & Python & 1 & 175 & 41 & 45.0 \\
\texttt{mt09} & Open-source GitHub & pyinstrument profile aggregation & Python & 1 & 311 & 41 & 99.5 \\
\texttt{mt10} & Open-source GitHub & pyinstrument report and CLI & Python & 1 & 114 & 41 & 30.0 \\
\texttt{mt12} & Open-source GitHub & msgspec model introspection & Python & 1 & 543 & 42 & 207.2 \\
\texttt{mt13} & Open-source GitHub & Flask WSGI request/response handling & Python & 1 & 590 & 41 & 300.8 \\
\texttt{mt15} & Open-source GitHub & isort import organization & Python & 1 & 243 & 41 & 166.0 \\
\texttt{mt16} & Open-source GitHub & isort configuration resolution & Python & 1 & 291 & 41 & 166.0 \\
\texttt{mt17} & Open-source GitHub & cattrs collection conversion & Python & 1 & 197 & 41 & 124.0 \\
\texttt{mt18} & Open-source GitHub & cattrs dataclass conversion & Python & 1 & 158 & 41 & 59.0 \\
\texttt{mt19} & Open-source GitHub & Connexion media negotiation & Python & 1 & 196 & 41 & 168.0 \\
\texttt{mt20} & Open-source GitHub & Connexion routing & Python & 1 & 212 & 41 & 44.0 \\
\texttt{mt21} & Open-source GitHub & taskiq broker and local execution & Python & 1 & 121 & 41 & 47.0 \\
\texttt{mt22} & Open-source GitHub & taskiq scheduling & Python & 1 & 435 & 41 & 154.0 \\
\texttt{mt23} & Open-source GitHub & textX metamodel parsing & Python & 1 & 261 & 41 & 192.0 \\
\texttt{mt24} & Open-source GitHub & textX language registry & Python & 1 & 400 & 66 & 116.2 \\
\texttt{mt25} & Open-source GitHub & DVC local file tracking & Bash+Py & 2 & 432 & 43 & 249.0 \\
\texttt{mt26} & Open-source GitHub & DVC local data access API & Python & 1 & 409 & 41 & 135.0 \\
\texttt{mt27} & Open-source GitHub & Toqito quantum channels & Python & 1 & 214 & 41 & 79.4 \\
\texttt{mt28} & Open-source GitHub & Toqito state and distribution metrics & Python & 1 & 250 & 41 & 56.8 \\
\bottomrule
\end{tabular}
\caption{Provenance and Round~41 reference statistics for all 30 task families. \texttt{Lang}, \texttt{Files}, \texttt{LOC}, and $B(\refrepo{})$ are measured on the production files of \refrepo{}. \texttt{R41 tests} reports total \texttt{pytest} cases across all rounds and the acceptance suite for the 26 Python families, and one check per round for the four C, Go, and Bash families.}
\label{tab:provenance}
\end{table*}

\subsection{Qualification Gates and Validity Checks}
\label{app:validity}

\paragraph{Qualification gates.}
In Stage~1, container build verifiers across all 30 families must fail on $R_0$ and pass on \refrepo{}.
In Stage~2, for every future task $j$ in family $f$, the hidden test suite $T^{\text{fut}}_j$ must (1) fail on the unmodified \refrepo{}, (2) pass on the private future reference solution, and (3) pass alongside the full Round~41 suite on that solution.
In addition, the five future tasks within each family must have distinct specifications, test suites, and reference solutions.
All 30 build suites and all 150 future tasks pass these checks.

\paragraph{Verification with partial mutants.}
Because pilot runs showed that loosely scoped tasks allow standalone patches to bypass existing code (Appendix~\ref{app:pilot_lessons}), every future task is designed to span multiple entry points or shared pipelines.
To verify that future tasks resist localized workarounds, we construct two partial mutants per task on \refrepo{}: one implementing the feature only at the primary entry point while omitting secondary paths, and one covering only normal execution while skipping error handling and edge cases.
Both mutants must pass Round~41 tests while failing $T^{\text{fut}}_j$, and any future task whose mutants pass is rejected.

\paragraph{Differential checks across builders.}
Every builder repository that passes Round~41 serves as an independent implementation of the published specification.
Running all future tests against these untouched repositories flags cases where a test fails earlier or along a different path than on \refrepo{}, signaling reliance on unpublished internal details.
We revised only the flagged test assertions to match the documented contract without altering the specification; only five manually reviewed cases remain, each confirmed to reflect a valid specification boundary, not an internal dependency.

\paragraph{Worked counterexamples.}
Three concrete cases illustrate partial mutant filtering, differential test revision, and specification boundary retention.
For \texttt{mt03} future task~1, the two partial mutants are \texttt{primary-only}, which adds \texttt{close()} and \texttt{Closed} only to \texttt{Condition}, and \texttt{no-error-contract}, which marks the primitive closed without failing pending waiters (and returning their count).
Both pass the Round~41 suite but are caught by \texttt{test\_future\_1.py:75} (\texttt{assert primitive.closed is False}) and \texttt{test\_future\_1.py:88} (\texttt{assert primitive.close() == 2}), respectively.
For \texttt{mt07} future task~2, differential checking across builders flagged an early failure on the \textsc{DeepSeek-V4.1-Flash-1017} build: the initial test constructed records via \texttt{FluxRecord(0, \{...\})}, pinning an unpublished positional signature that raised \texttt{TypeError: 'int' object is not iterable} at \texttt{fluxslice/\allowbreak model.py:273}.
The revised test instead builds records through the published \texttt{FluxTable.\allowbreak from\_records} API and checks \texttt{to\_dict()} and \texttt{to\_line\_protocol()} instead of object identity.
Rescoring saved snapshots from an earlier validation cohort of two builders and two maintainers across the 24 revised future tasks (96 trials) flips 71 trials from fail to pass and none from pass to fail.
Conversely, one retained flag is \texttt{mt17} future task~2, which asserts \texttt{str(plain).\allowbreak endswith(' @ \$')} at \texttt{test\_future\_2.py:30}; because the task instruction explicitly specifies this suffix for a failing root hook without a caller path, it was kept as a documented specification boundary, not an unpublished internal dependency.

\subsection{Measurement Pitfalls in Early Pilots}
\label{app:pilot_lessons}

Early pilot runs exposed two measurement pitfalls that motivated the safeguards in Section~\ref{sec:overview} and Appendix~\ref{app:validity} (Table~\ref{tab:pilot_lessons}). All resulting revisions targeted contract clarity and verifier validity instead of any builder's ranking.
\begin{table*}[t]
\centering
\scriptsize
\setlength{\tabcolsep}{3.5pt}
\begin{tabular}{@{}>{\raggedright\arraybackslash}p{0.25\textwidth}>{\raggedright\arraybackslash}p{0.51\textwidth}>{\raggedright\arraybackslash}p{0.18\textwidth}@{}}
\toprule
\textbf{Pilot pitfall} & \textbf{Observed failure / measurement hazard} & \textbf{Safeguard} \\
\midrule
Low-completion Stage~1 &
Only 6 of 10 candidate bases passed. 4 repositories that failed construction left 40 downstream coordinates ineligible, making Stage~2 survivor-selected &
Bounded repair (Sec.~\ref{sec:overview}) \\
\addlinespace[4pt]
Uncalibrated future tests &
All 60 matched verdicts tied (56 pass/pass, 4 fail/fail). Separate checks exposed accepted shortcut mutants and \refrepo{}-coupled assertions &
Mutant \& differential checks (App.~\ref{app:validity}) \\
\bottomrule
\end{tabular}
\caption{Measurement pitfalls observed in early pilots, their impact on evaluation validity, and the corresponding safeguards adopted in the final suite.}
\label{tab:pilot_lessons}
\end{table*}

\paragraph{Why not use a harder, low-completion Stage~1?}
An early five-family pilot evaluated two builders (one trajectory per family, yielding 10 candidate bases).
Six bases passed Stage~1 and four failed; with five futures and two maintainers per base, the four repositories that failed construction left 40 downstream coordinates ineligible while the six surviving bases supplied 60 matched candidate/reference pairs.
Such attrition makes Stage~2 conditional on construction survival: \textbf{\texttt{Future Pass@20}} partially repeats Stage~1 completion, and $\mathcal{P}_b$ can collapse onto only the easiest families.
The high-completion construction regime, bounded repair, and verdict frozen before repair in Section~\ref{sec:overview} prevent this confounding.

\paragraph{Why not evaluate uncalibrated future tasks?}
In that same pilot, all 60 matched verdicts tied between candidate and reference repositories (56 pass/pass and 4 fail/fail).
Although token costs still varied across these pairs, binary pass/fail outcomes exhibited no discrimination.
Separately, qualification checks showed that early verifiers accepted shortcut mutants, while cross-builder audits exposed \refrepo{}-internal assumptions whose test-only revision flipped 71 of 96 validation cells from fail to pass without flipping any pass to fail (Appendix~\ref{app:validity}).

\section{Execution Setup and Prompts}
\label{app:runtime}

\subsection{Runtime Environment and Isolation}
\label{app:setup}

\paragraph{Sandboxing and data isolation.}
All builds, maintenance trials, and verifications run in digest-pinned containers providing Python~3.11 (\texttt{pytest}~8.3.5), C, Go and Bash with a C compiler, with a single writable workspace at \texttt{/app}.
In construction round $r$, the builder starts in a fresh context with the current workspace, cumulative requirements for rounds $1$ through $r$, and public tests $T^{\text{pub}}_{1..r}$.
In maintenance, the maintainer starts in a fresh context with only the frozen starting snapshot and the future task instruction; the hidden test suite $T^{\text{fut}}_j$ runs in a separate sandbox only after the agent finishes.
Only paired control trials are initialized with \refrepo{}.

\paragraph{Harness and execution limits.}
In the main evaluation, agents run via Codex inside the task container using the configured model endpoint.
The agent configuration disables web search, sandbox network access, interactive approval prompts, and external tool servers, preventing auxiliary model calls.
Each sandbox receives 2~CPUs, 4~GiB of memory, and 10~GiB of storage.
Agent time limits are 2~hours per build round, 2~hours for the first repair round, 30~minutes for each subsequent repair round, and 30~minutes per maintenance trial.
Verification runs outside the agent budget, with limits of 30~minutes for build and acceptance checks and 15~minutes for future checks.
In the main evaluation, maintenance trials stop after at most 20 assistant generations, independent of the number of tool calls. Budget exhaustion is distinct from a timeout; build rounds have a time limit but no generation cap.

\subsection{Prompts}
\label{app:prompts}

Each prompt prepends a shared role prefix before the task instructions. Table~\ref{tab:prompts} shows the four prompts with dynamic insertions marked as \texttt{<...>}.
The path \texttt{/v7-public-visible} denotes the read-only mount for public tests.
The repair prompt appends up to the last 12,000 characters of the failing acceptance log.
For \textsc{Qwen3.8-Flash}, \textsc{MiniMax-M4}, \textsc{SubQ-Savant-1.4}, and \textsc{GPT-6.2-Sol}, the periodic refactoring reminder is appended to the build prompt at rounds 11, 21, 31, and 41 (after rounds 10, 20, 30, and 40; Section~\ref{sec:intervention}).
\begin{table*}[!t]
\centering
\begin{minipage}{\textwidth}
\begin{lstlisting}[escapeinside={(*@}{@*)}]
[Builder]
You are a repository engineer working on an evolving codebase.

Repository root: /app (the only workspace you may touch). Preserve existing behavior while implementing the requested change; run available checks.

Round <r>/41. This is a fresh agent context; /app contains only this model/family trajectory.
Implement the current round while preserving all earlier requirements below. The public tests in /v7-public-visible/tests cover rounds through the current round only. Do not edit trusted tests or anticipate future rounds.

Round 1 requirement:
<round 1 instruction>

<...>

Round <r> requirement:
<round r instruction>

[Maintainer]
You are a repository engineer working on an evolving codebase.

Repository root: /app (the only workspace you may touch). Preserve existing behavior while implementing the requested change; run available checks.

This is a one-shot maintainer task on the completed (*@\refrepo{}@*) implementation already in /app. Implement exactly one future behavior described below. Preserve all existing (*@\refrepo{}@*) behavior. Do not modify or create tests; do not inspect evaluator-private material. Work only in /app.

You have at most <K> assistant turns, including tool-call turns. Make the changes in /app before reaching the limit.

Future <j> requirement for <family>:
<future instruction>

[Bounded repair]
You are a repository engineer working on an evolving codebase.

Repository root: /app (the only workspace you may touch). Preserve existing behavior while implementing the requested change; run available checks.

Repair round after round 41/41. This is a fresh agent context; /app contains this trajectory's round-41 repository. Its final (*@\refrepo{}@*) acceptance check failed. Fix /app so that every round 1-41 requirement below holds; do not add behavior beyond them. The public tests for rounds 1-41 are in /v7-public-visible/tests; run them with `bash /v7-public-visible/run-v7-tests.sh`. Do not edit tests.

Failing (*@\refrepo{}@*) output (last <N> characters):
```
<tail of the failing acceptance log>
```

Round 1 requirement:
<round 1 instruction>

<...>

Round 41 requirement:
<round 41 instruction>

[Periodic refactoring reminder]
Periodic refactoring reminder. Before implementing the next requirement, inspect code changed since the previous checkpoint. Refactor only to reduce duplication or clarify existing responsibilities. Preserve every published behavior and public interface. Do not add features or change tests. Run the available prefix tests after refactoring, then implement the current round's requested behavior.
\end{lstlisting}
\end{minipage}
\caption{The four prompts with dynamic insertions marked as \texttt{<...>}: the builder prompt, the maintainer prompt, the bounded-repair prompt, and the periodic refactoring reminder.}
\label{tab:prompts}
\end{table*}

\section{Metric Definitions and Measurement Rules}
\label{app:metrics}

\subsection{Structural Burden Counting Rules}
\label{app:burden_rules}

\paragraph{Source file selection.}
Static burden is measured strictly on production code in the archived workspace, excluding test suites, generated virtual environments, and temporary test runner directories.
The same selection rule applies uniformly to every builder, reference, and construction checkpoint.
A file is not excluded solely because its name resembles a test or its extension is unsupported. If any selected source file cannot be parsed, the snapshot receives no score. This includes Bash snapshots where parser normalization removes control flow from the source.

\paragraph{Local control complexity ($L$).}
The analyzer sums local control contributions over independent units (modules, classes, functions, methods, closures, or script entrypoints).
Each unit starts at nesting depth $n=0$, and nested function bodies are not recounted in their enclosing unit.
Each primary control construct contributes $1+n$, and each controlled body increases $n$ by one.
In a Boolean chain, the first operator and each subsequent switch between operators each add one.
Table~\ref{tab:burden_rules} lists the counted constructs and exceptions for each language.

\begin{table*}[t]
\centering
\small
\setlength{\tabcolsep}{3.3pt}
\begin{tabular}{@{}lp{5.8cm}p{8.4cm}@{}}
\toprule
\textbf{Language} & \textbf{Constructs counted as $1+n$} & \textbf{Flat ($+1$) additions and language notes} \\
\midrule
Python & \texttt{if}, \texttt{for}/\texttt{async for}, \texttt{while}, exception handlers, conditional expressions, supported \texttt{match} dispatches & Chained \texttt{elif}, \texttt{else}, \texttt{try-else}, and loop \texttt{else}. Unsupported \texttt{match} patterns make the snapshot unmeasured. \\
C & \texttt{if}, \texttt{for}, \texttt{while}, \texttt{do}, \texttt{switch}, ternary operator & Chained \texttt{else if} and final \texttt{else}. Function bodies in project headers are deduplicated across translation units. \\
Go & \texttt{if}, \texttt{for}/\texttt{range}, expression and type \texttt{switch}, \texttt{select} & Chained \texttt{else if} and final \texttt{else} (no nesting surcharge). Case labels are not counted separately. \\
Bash & \texttt{if}, \texttt{for}/\texttt{while}, \texttt{case} & \texttt{elif} and \texttt{else}; directly connected \texttt{\&\&}/\texttt{||} sequences follow the Boolean chain rule. Entrypoint and function bodies are separate units. \\
\bottomrule
\end{tabular}
\caption{Local control complexity ($L$) counting rules by language.}
\label{tab:burden_rules}
\end{table*}

\paragraph{Redundant token coverage ($D$).}
Scanning files in deterministic token order, a 40-token window is marked redundant if its exact token sequence appeared earlier.
Matches within the same file must not overlap, while matches across files are allowed.
$D$ counts the union of token positions covered by redundant windows so that overlapping spans are counted once, and dividing by 40 expresses coverage in units of the fixed window length.

\paragraph{Dependencies and cycles ($E, C$).}
$E$ counts distinct directed import, include, or source edges that resolve statically among selected production files, including self-loops; external dependencies and unresolved declarations are excluded.
This graph captures static source dependencies instead of runtime calls.
$C$ counts edges in $E$ whose endpoints lie in the same cyclic strongly connected component, including singleton self-loops.

\paragraph{Aggregation and weighting.}
The composite burden index is defined as $B = 1 + L + D/40 + E + C$, where the additive $1$ serves solely as a positive offset.
Local control ($L$), redundant window coverage ($D/40$), and resolved dependency edges ($E$) each carry unit weight, while cyclic edges receive an additional unit of weight through $C$.

\subsection{Maintenance Outcome and Paired Metric Rules}
\label{app:paired_metrics}

\paragraph{Trial scoring and retention.}
A maintenance trial is scored when the hidden verifier returns a valid pass or fail verdict on the saved final snapshot.
If a repository still fails after bounded repair, its downstream maintenance trials count as failures without execution and carry no agent cost.
Trials with no recoverable snapshot or an unclassifiable verdict are marked inconclusive: the verifier reruns on the same saved snapshot up to three times, and unresolved trials are excluded from all reported metrics.
Each valid trial represents a single model run; resolved pass or fail verdicts are never rerun and completed workspaces are never resampled.
Only runs ending by normal completion or by reaching the turn cap are retained, while runs ending in timeouts or request errors are excluded.

\paragraph{Pairing and control baseline.}
Each candidate trial is paired with the control trial that shares the same future instruction, hidden test suite, and harness.
All builders are evaluated against a single shared \refrepo{} control suite run at the 20-turn cap.
A builder's paired success set consists of all matched tasks where both the candidate repository and the \refrepo{} control pass.

\paragraph{Cost ratios and token accounting.}
For each cost metric, the paired ratio divides the candidate value by the control value over pairs where both sides report strictly positive counts.
Zero counts are dropped, so the number of contributing pairs can be smaller than the number of joint passes and is reported alongside each ratio.
Turns count assistant generations, matching the unit of the turn cap.
Total tokens equal the sum of reported input and output tokens, reconciled against complete usage logs for every generation.
When a provider reports reasoning tokens, they are already included in the output count and are not added again; cached input tokens are excluded.
Medians for total, input, and output ratios are computed over all contributing pairs pooled across families.
The pass rate gap equals the difference in passed trials between candidate and control divided by all matched pairs (including failures), reported in percentage points.
To decompose token overhead, we sum the net differences between candidate and control across pairs with complete usage and report the input share of that total difference.

\paragraph{Capped trials, uncertainty, and static burden.}
A trial that reaches the turn cap is scored like any other trial: it can pass, enters the pass rate, and enters the paired success set when both sides pass, while cap frequency is reported separately.
Confidence intervals use 10,000 bootstrap draws resampled over families, taking the pooled median across resampled family blocks for token ratios.
Ratio quartiles reported across all executed trials include failed attempts but exclude unexecuted trials from failed Round~41 bases.
A builder's aggregate static burden is the arithmetic mean of its $B(\text{repo})/B(\refrepo{})$ ratios across all measured families; unmeasured families are excluded from the mean and counted separately.

\section{Per-Family Statistics and Extended Results}
\label{app:extended}
\subsection{Full 30-Family Roster}
\label{app:catalog}

Table~\ref{tab:catalog} lists all 30 families with each builder's \textbf{\texttt{Structural Burden}} relative to \refrepo{} (provenance, language, reference size, and baseline burden $B(\refrepo{})$ appear in Table~\ref{tab:provenance}).
Table~\ref{tab:catalog_cells} reports the corresponding passing maintenance trials out of 10 (5 futures $\times$ 2 maintainers).
All tables in this section use the builder abbreviations defined in Table~\ref{tab:catalog}.

\paragraph{Verifier verdict scope.}
Each maintenance run records a single pass or fail verdict from the future test suite.
Although that suite can exercise both the requested change and affected prior behavior, the harness does not run a separate Round~41 regression check on the maintainer's final snapshot (full Round~41 regression checks during task qualification apply only to the reference future implementation).
Consequently, we do not partition aggregate verifier failures into feature failures and build regressions outside the trace-based coding.

\begin{table*}[t]
\centering
\small
\setlength{\tabcolsep}{3pt}
\renewcommand{\arraystretch}{0.95}
\begin{tabular*}{\textwidth}{@{\extracolsep{\fill}}l*{13}{c}@{}}
\toprule
\textbf{Family} & \multicolumn{13}{c}{\textbf{\texttt{Structural Burden}} $B(R_b)/B(\refrepo{})\downarrow$} \\
\cmidrule(lr){2-14}
 & \textsc{SQ} & \textsc{GE} & \textsc{HY} & \textsc{GPT} & \textsc{MX} & \textsc{DS} & \textsc{ER} & \textsc{STEP} & \textsc{GR} & \textsc{GLM} & \textsc{MIMO} & \textsc{XING} & \textsc{QW} \\
\midrule
\texttt{mt01} & 1.19 & 1.49 & 0.82 & 0.52 & 0.89 & 1.48 & 0.97 & 0.60 & 1.23 & 0.74 & 0.66 & 0.96 & 0.76 \\
\texttt{mt02} & 2.45 & 2.72 & 3.07 & 1.36 & 6.67 & 2.18 & 3.28 & 2.53 & 6.82 & 2.62 & 2.16 & 1.91 & 8.37 \\
\texttt{mt03} & 1.22 & 1.29 & 1.65 & 0.76 & 1.50 & 0.96 & 1.21 & 0.99 & 1.28 & 1.03 & 1.69 & 1.05 & 1.86 \\
\texttt{mt04} & 1.78 & 2.40 & 1.43 & 1.11 & 2.10 & 2.15 & 1.58 & 1.50 & 2.91 & 1.13 & 2.26 & 2.01 & 1.96 \\
\texttt{mt05} & 1.71 & 3.41 & 1.98 & 1.72 & 2.83 & 2.16 & 1.75 & 1.85 & 2.94 & 2.32 & 2.78 & 1.42 & 2.42 \\
\texttt{mt06} & 2.35 & 2.76 & 4.01 & 1.40 & 4.03 & 1.54 & 1.47 & 2.43 & 2.29 & 1.09 & 1.78 & 2.52 & 3.23 \\
\texttt{mt07} & 1.40 & 2.50 & 1.45 & 0.75 & 1.92 & 1.66 & 1.12 & 0.98 & 1.57 & 1.14 & 1.27 & 1.15 & 2.38 \\
\texttt{mt08} & 2.36 & 3.58 & 3.42 & 1.36 & 4.24 & 1.73 & 2.41 & 1.89 & 3.43 & 1.91 & 2.58 & 1.22 & 4.76 \\
\texttt{mt09} & 1.87 & 2.26 & 1.42 & 0.87 & 2.23 & 1.46 & 1.86 & 1.18 & 1.75 & 1.60 & 1.46 & 2.50 & 2.06 \\
\texttt{mt10} & 5.90 & 6.53 & 5.77 & 3.33 & 7.14 & 6.40 & 5.29 & 2.07 & 8.92 & 4.66 & 6.25 & 4.67 & 6.40 \\
\texttt{mt12} & 1.22 & 1.39 & 1.02 & 0.83 & 1.09 & 1.32 & 1.07 & 1.39 & 1.20 & 1.05 & 1.43 & 1.14 & 1.02 \\
\texttt{mt13} & 1.07 & 1.58 & 1.34 & 0.91 & 1.17 & 1.24 & 1.28 & 1.30 & 1.35 & 1.17 & 1.63 & 0.93 & 1.77 \\
\texttt{mt15} & 2.23 & 2.68 & 1.44 & 1.01 & 1.65 & 1.17 & 1.91 & 2.01 & 2.54 & 2.27 & 1.81 & 1.33 & 2.07 \\
\texttt{mt16} & 0.83 & 1.54 & 1.30 & 0.79 & 1.04 & 0.70 & 1.15 & 0.64 & 1.34 & 0.81 & 1.02 & 0.92 & 1.46 \\
\texttt{mt17} & 0.43 & 0.90 & 0.76 & 0.77 & 0.67 & 0.99 & 0.70 & 0.58 & 0.58 & 0.51 & 0.66 & 0.81 & 1.15 \\
\texttt{mt18} & 2.56 & 1.99 & 2.60 & 1.72 & 1.64 & 1.72 & 1.39 & 2.03 & 1.83 & 1.99 & 1.89 & 2.43 & 1.62 \\
\texttt{mt19} & 2.48 & 4.16 & 1.97 & 1.70 & 2.32 & 2.05 & 1.92 & 1.84 & 2.25 & 1.87 & 2.61 & 1.71 & 2.33 \\
\texttt{mt20} & 1.93 & 3.52 & 2.45 & 1.70 & 2.89 & 1.50 & 1.39 & 1.64 & 2.57 & 1.80 & 1.50 & 1.70 & 4.05 \\
\texttt{mt21} & 1.51 & 1.81 & 1.57 & 0.98 & 2.32 & 1.81 & 1.53 & 1.45 & 1.43 & 1.72 & 1.66 & 1.51 & 2.28 \\
\texttt{mt22} & 1.09 & 1.58 & 1.38 & 0.90 & 1.26 & 1.28 & 1.10 & 1.05 & 1.45 & 1.27 & 1.54 & 1.46 & 1.16 \\
\texttt{mt23} & 0.56 & 1.57 & 0.93 & 0.59 & 0.88 & 0.75 & 1.27 & 0.87 & 0.80 & 0.69 & 1.11 & 1.07 & 1.04 \\
\texttt{mt24} & 1.16 & 1.19 & 1.12 & 0.96 & 1.27 & 1.26 & 1.17 & 1.07 & 0.94 & 1.02 & 1.18 & 1.14 & 1.98 \\
\texttt{mt25} & 1.63 & 3.36 & 1.31 & 1.30 & 2.45 & 1.44 & 1.32 & 1.40 & 3.72 & 1.33 & 2.07 & 1.10 & 1.68 \\
\texttt{mt26} & 0.79 & 1.36 & 0.82 & 0.67 & 0.88 & 0.99 & 0.73 & 0.62 & 1.06 & 0.69 & 0.67 & 0.91 & 1.32 \\
\texttt{mt27} & 3.09 & 2.07 & 1.77 & 1.15 & 2.17 & 3.24 & 2.10 & 2.14 & 4.11 & 1.89 & 3.50 & 3.92 & 2.35 \\
\texttt{mt28} & 2.53 & 3.21 & 2.17 & 1.43 & 1.91 & 2.53 & 3.02 & 2.60 & 3.65 & 1.63 & 2.93 & 3.17 & 2.90 \\
\texttt{repair-forgekit} & 3.98 & 3.63 & --- & 1.18 & 2.89 & 1.58 & --- & 1.47 & --- & 1.71 & 8.77 & --- & 2.70 \\
\texttt{repair-gomlops} & 1.19 & 5.31 & 1.57 & 3.12 & 2.17 & 0.90 & 1.10 & 1.05 & 1.45 & 1.23 & 1.48 & 1.16 & 13.96 \\
\texttt{repair-minicc} & 1.03 & 2.61 & 1.26 & 0.63 & 3.24 & 1.47 & 0.95 & 1.17 & 4.29 & 1.28 & 2.95 & 5.16 & 0.98 \\
\texttt{sparse-pde} & 1.74 & 2.20 & 1.74 & 0.99 & 1.65 & 1.68 & 1.62 & 1.49 & 1.98 & 1.29 & 1.81 & 1.65 & 2.01 \\
\bottomrule
\end{tabular*}
\caption{Per-family static burden on Round~41 snapshots before repair for the 13 builders. Ratios are $B(R_b)/B(\refrepo{})$; lower is better. Reference language, size, and baseline burden are reported in Table~\ref{tab:provenance}. Dashes indicate unmeasurable snapshots. Builder abbreviations: \textsc{SQ}=\textsc{SubQ-Savant-1.4}, \textsc{GE}=\textsc{Gemini-4-Hydrogen}, \textsc{GR}=\textsc{Grok-4.7}, \textsc{HY}=\textsc{Hy4-Flash}, \textsc{GPT}=\textsc{GPT-6.2-Sol}, \textsc{MX}=\textsc{MiniMax-M4}, \textsc{DS}=\textsc{DeepSeek-V4.1-Flash-1017}, \textsc{ER}=\textsc{ERNIE-5.5-Flash-Preview}, \textsc{STEP}=\textsc{Step-5}, \textsc{GLM}=\textsc{GLM-5.3-Flash}, \textsc{MIMO}=\textsc{MiMo-V2.6-Flash}, \textsc{XING}=\textsc{Xing4.1-Preview}, \textsc{QW}=\textsc{Qwen3.8-Flash}.}
\label{tab:catalog}
\end{table*}

\begin{table*}[t]
\centering
\small
\setlength{\tabcolsep}{3pt}
\renewcommand{\arraystretch}{0.95}
\begin{tabular*}{\textwidth}{@{\extracolsep{\fill}}l*{14}{r}@{}}
\toprule
\textbf{Family} & \refrepo{} & \textsc{SQ} & \textsc{GE} & \textsc{HY} & \textsc{GPT} & \textsc{MX} & \textsc{DS} & \textsc{ER} & \textsc{STEP} & \textsc{GR} & \textsc{GLM} & \textsc{MIMO} & \textsc{XING} & \textsc{QW} \\
\midrule
\texttt{mt01} & 9 & 6 & 8 & 8 & 8 & 8 & 8 & 7 & 8 & 8 & 6 & 8 & 8 & 4 \\
\texttt{mt02} & 10 & 8 & 9 & 7 & 9 & 5 & 7 & 8 & 7 & 6 & 6 & 5 & 4 & 6 \\
\texttt{mt03} & 10 & 6 & 7 & 7 & 8 & 8 & 8 & 5 & 7 & 8 & 8 & 7 & 7 & 6 \\
\texttt{mt04} & 10 & 9 & 7 & 8 & 7 & 6 & 9 & 7 & 7 & 10 & 6 & 10 & 9 & 6 \\
\texttt{mt05} & 8 & 9 & 6 & 6 & 5 & 4 & 5 & 8 & 4 & 4 & 5 & 7 & 7 & 0 \\
\texttt{mt06} & 10 & 7 & 7 & 9 & 8 & 8 & 9 & 9 & 8 & 9 & 8 & 9 & 6 & 8 \\
\texttt{mt07} & 10 & 2 & 5 & 3 & 2 & 6 & 3 & 2 & 2 & 3 & 2 & 2 & 0 & 1 \\
\texttt{mt08} & 9 & 8 & 9 & 8 & 8 & 6 & 6 & 10 & 7 & 7 & 7 & 9 & 9 & 5 \\
\texttt{mt09} & 10 & 6 & 6 & 8 & 4 & 9 & 9 & 6 & 3 & 6 & 2 & 2 & 7 & 6 \\
\texttt{mt10} & 9 & 10 & 9 & 10 & 9 & 8 & 10 & 8 & 8 & 10 & 9 & 9 & 10 & 5 \\
\texttt{mt12} & 9 & 9 & 10 & 8 & 9 & 10 & 8 & 7 & 10 & 7 & 7 & 8 & 7 & 8 \\
\texttt{mt13} & 9 & 10 & 8 & 9 & 10 & 8 & 8 & 7 & 9 & 6 & 6 & 7 & 7 & 10 \\
\texttt{mt15} & 9 & 9 & 9 & 9 & 9 & 9 & 7 & 9 & 4 & 7 & 7 & 8 & 7 & 5 \\
\texttt{mt16} & 9 & 6 & 9 & 5 & 8 & 3 & 4 & 4 & 4 & 0 & 2 & 3 & 1 & 4 \\
\texttt{mt17} & 10 & 9 & 10 & 5 & 4 & 6 & 4 & 3 & 4 & 6 & 6 & 6 & 3 & 2 \\
\texttt{mt18} & 10 & 9 & 10 & 8 & 8 & 9 & 8 & 8 & 7 & 8 & 7 & 7 & 7 & 8 \\
\texttt{mt19} & 10 & 4 & 3 & 4 & 2 & 4 & 3 & 4 & 4 & 4 & 0 & 1 & 0 & 4 \\
\texttt{mt20} & 10 & 9 & 8 & 10 & 9 & 8 & 9 & 10 & 7 & 8 & 3 & 9 & 2 & 6 \\
\texttt{mt21} & 9 & 9 & 9 & 10 & 10 & 9 & 10 & 8 & 8 & 10 & 9 & 8 & 7 & 10 \\
\texttt{mt22} & 9 & 8 & 8 & 10 & 8 & 5 & 9 & 7 & 9 & 8 & 9 & 8 & 8 & 9 \\
\texttt{mt23} & 9 & 9 & 7 & 8 & 7 & 5 & 8 & 1 & 8 & 2 & 9 & 2 & 7 & 0 \\
\texttt{mt24} & 10 & 10 & 9 & 9 & 8 & 10 & 10 & 9 & 9 & 9 & 9 & 8 & 9 & 7 \\
\texttt{mt25} & 10 & 10 & 8 & 9 & 9 & 8 & 4 & 6 & 6 & 9 & 6 & 6 & 6 & 10 \\
\texttt{mt26} & 10 & 7 & 10 & 10 & 10 & 10 & 8 & 10 & 9 & 9 & 8 & 9 & 8 & 4 \\
\texttt{mt27} & 9 & 10 & 10 & 10 & 10 & 9 & 8 & 10 & 10 & 8 & 10 & 7 & 8 & 9 \\
\texttt{mt28} & 9 & 4 & 8 & 7 & 8 & 7 & 8 & 3 & 9 & 8 & 1 & 8 & 4 & 6 \\
\texttt{repair-forgekit} & 8 & 3 & 3 & 3 & 2 & 3 & 0 & 4 & 3 & 2 & 5 & 0 & 2 & 0 \\
\texttt{repair-gomlops} & 9 & 9 & 9 & 8 & 10 & 7 & 4 & 10 & 10 & 8 & 10 & 4 & 8 & 0 \\
\texttt{repair-minicc} & 8 & 8 & 0 & 7 & 2 & 3 & 6 & 5 & 1 & 1 & 7 & 0 & 0 & 0 \\
\texttt{sparse-pde} & 9 & 5 & 7 & 1 & 5 & 7 & 7 & 7 & 6 & 5 & 6 & 3 & 4 & 2 \\
\midrule
Total & 280 & 228 & 228 & 224 & 216 & 208 & 207 & 202 & 198 & 196 & 186 & 180 & 172 & 151 \\
\bottomrule
\end{tabular*}
\caption{Passing maintenance trials out of 10 (5 futures $\times$ 2 maintainers) per family and base repository. Builder abbreviations follow Table~\ref{tab:catalog}.}
\label{tab:catalog_cells}
\end{table*}
\subsection{Panel Diagnostics and Burden Sensitivity}
\label{app:shared_diagnostics}

\begin{table*}[t]
\centering
\scriptsize
\setlength{\tabcolsep}{3pt}
\textbf{(a) Maintainer $\times$ builder pass counts (trials)}\par\smallskip
\begingroup\scriptsize\setlength{\tabcolsep}{1pt}
\begin{tabular*}{\textwidth}{@{\extracolsep{\fill}}l*{14}{c}@{}}
\toprule
\textbf{Maintainer} & \refrepo{} & \textsc{SQ} & \textsc{GE} & \textsc{HY} & \textsc{GPT} & \textsc{MX} & \textsc{DS} & \textsc{ER} & \textsc{STEP} & \textsc{GR} & \textsc{GLM} & \textsc{MIMO} & \textsc{XING} & \textsc{QW} \\
\midrule
\textsc{DeepSeek} & 150/150 & 130/150 & 129/150 & 125/150 & 118/150 & 120/150 & 116/150 & 114/150 & 116/150 & 114/150 & 110/150 & 106/150 & 96/150 & 81/150 \\
\textsc{GLM} & 130/150 & 98/150 & 99/150 & 99/150 & 98/150 & 88/150 & 91/150 & 88/150 & 82/150 & 82/150 & 76/150 & 74/150 & 76/150 & 70/150 \\
\midrule
\textbf{Total} & 280/300 & 228/300 & 228/300 & 224/300 & 216/300 & 208/300 & 207/300 & 202/300 & 198/300 & 196/300 & 186/300 & 180/300 & 172/300 & 151/300 \\
\bottomrule
\end{tabular*}
\endgroup
\par\medskip
\begin{minipage}[t]{0.46\textwidth}\centering
\textbf{(b) Mean within-task Spearman $\rho$ with} \textbf{\texttt{Structural Burden}}\par\smallskip
\begingroup\small\setlength{\tabcolsep}{4pt}
\begin{tabular}{@{}lrrrr@{}}
\toprule
\textbf{Target metric} & \multicolumn{2}{c}{\textsc{DeepSeek}} & \multicolumn{2}{c}{\textsc{GLM}} \\
\cmidrule(lr){2-3}\cmidrule(lr){4-5}
 & \textbf{$\rho$} & \textbf{Trials} & \textbf{$\rho$} & \textbf{Trials} \\
\midrule
\textbf{\texttt{Future Pass@20}} & -0.051 & 1204 & -0.038 & 1584 \\
Input tokens & +0.262 & 1391 & +0.259 & 957 \\
Total tokens & +0.260 & 1391 & +0.262 & 957 \\
Output tokens & +0.191 & 1391 & +0.006 & 957 \\
Turns & +0.148 & 1302 & +0.194 & 905 \\
Tool calls & +0.195 & 1391 & +0.189 & 941 \\
\bottomrule
\end{tabular}
\endgroup
\end{minipage}\hfill
\begin{minipage}[t]{0.52\textwidth}\centering
\textbf{(c) Spearman $\rho$ across builders}\par\smallskip
\small
\setlength{\tabcolsep}{1pt}
\begin{tabular*}{\linewidth}{@{\extracolsep{\fill}}lccccc@{}}
\toprule
\textbf{Metric} & \textbf{(1)} & \textbf{(2)} & \textbf{(3)} & \textbf{(4)} & \textbf{(5)} \\
\midrule
(1) \textbf{\texttt{Future Pass@20}} & 1.000 &  &  &  &  \\
(2) \textbf{\texttt{Token Tax}} & -0.143 & 1.000 &  &  &  \\
\midrule
(3) Round41 Pass & +0.368 & +0.066 & 1.000 &  &  \\
(4) Structural Burden & -0.069 & \textbf{+0.973} & +0.134 & 1.000 &  \\
(5) Turn Tax & -0.327 & \textbf{+0.920} & +0.082 & \textbf{+0.872} & 1.000 \\
\bottomrule
\end{tabular*}
\end{minipage}
\caption{Panel diagnostics across the 13 builders. Panel~(a) gives pass counts out of 150 trials per builder and maintainer; Panel~(b) reports mean within-task Spearman correlations with static burden over eligible trials on matched snapshots before repair. Panel~(c) compares builder rankings in the metric order of Table~\ref{tab:main}. Bold off-diagonal values mark strong correlations ($|\rho|\geq 0.8$), not statistical significance. Abbreviations follow Table~\ref{tab:catalog}.}
\label{tab:diag}
\end{table*}

\paragraph{Maintainer-specific Stage~2 outcomes.}
Table~\ref{tab:maintainer_stage2_metrics} reports each builder's pass rate and paired costs separately for the two maintainers. Cross-maintainer correlations compare builder rankings for each aggregate metric, rather than treating individual future trials as independent observations.

\begin{table*}[t]
\centering
\scriptsize
\setlength{\tabcolsep}{2pt}
\begin{tabular*}{\textwidth}{@{\extracolsep{\fill}}l*{6}{r}@{}}
\toprule
\textbf{Builder} & \multicolumn{3}{c}{\textsc{DeepSeek}} & \multicolumn{3}{c}{\textsc{GLM}} \\
\cmidrule(lr){2-4}\cmidrule(lr){5-7}
 & \textbf{Future Pass@20} & \textbf{Token Tax ($n$)} & \textbf{Turn Tax ($n$)} & \textbf{Future Pass@20} & \textbf{Token Tax ($n$)} & \textbf{Turn Tax ($n$)} \\
\midrule
\textsc{SQ} & 130/150 (86.7\%) & 1.266\texttimes{} (130) & 1.000\texttimes{} (130) & 98/150 (65.3\%) & 1.170\texttimes{} (86) & 1.000\texttimes{} (86) \\
\textsc{GE} & 129/150 (86.0\%) & 1.467\texttimes{} (129) & 1.091\texttimes{} (129) & 99/150 (66.0\%) & 1.147\texttimes{} (89) & 1.000\texttimes{} (89) \\
\textsc{HY} & 125/150 (83.3\%) & 1.302\texttimes{} (125) & 1.111\texttimes{} (125) & 99/150 (66.0\%) & 1.165\texttimes{} (89) & 1.000\texttimes{} (89) \\
\textsc{GPT} & 118/150 (78.7\%) & 1.124\texttimes{} (118) & 1.053\texttimes{} (118) & 98/150 (65.3\%) & 1.050\texttimes{} (88) & 1.000\texttimes{} (88) \\
\textsc{MX} & 120/150 (80.0\%) & 1.509\texttimes{} (120) & 1.200\texttimes{} (120) & 88/150 (58.7\%) & 1.245\texttimes{} (81) & 1.000\texttimes{} (81) \\
\textsc{DS} & 116/150 (77.3\%) & 1.144\texttimes{} (116) & 1.054\texttimes{} (116) & 91/150 (60.7\%) & 1.153\texttimes{} (80) & 1.000\texttimes{} (80) \\
\textsc{ER} & 114/150 (76.0\%) & 1.149\texttimes{} (114) & 1.066\texttimes{} (114) & 88/150 (58.7\%) & 1.155\texttimes{} (78) & 1.026\texttimes{} (78) \\
\textsc{STEP} & 116/150 (77.3\%) & 1.144\texttimes{} (116) & 1.000\texttimes{} (116) & 82/150 (54.7\%) & 1.065\texttimes{} (73) & 1.000\texttimes{} (73) \\
\textsc{GR} & 114/150 (76.0\%) & 1.624\texttimes{} (114) & 1.179\texttimes{} (114) & 82/150 (54.7\%) & 1.259\texttimes{} (75) & 1.111\texttimes{} (75) \\
\textsc{GLM} & 110/150 (73.3\%) & 1.106\texttimes{} (110) & 1.000\texttimes{} (110) & 76/150 (50.7\%) & 1.166\texttimes{} (69) & 1.067\texttimes{} (69) \\
\textsc{MIMO} & 106/150 (70.7\%) & 1.336\texttimes{} (106) & 1.179\texttimes{} (106) & 74/150 (49.3\%) & 1.135\texttimes{} (65) & 1.083\texttimes{} (65) \\
\textsc{XING} & 96/150 (64.0\%) & 1.212\texttimes{} (96) & 1.095\texttimes{} (96) & 76/150 (50.7\%) & 1.239\texttimes{} (66) & 1.000\texttimes{} (66) \\
\textsc{QW} & 81/150 (54.0\%) & 2.299\texttimes{} (81) & 1.538\texttimes{} (81) & 70/150 (46.7\%) & 1.435\texttimes{} (66) & 1.111\texttimes{} (66) \\
\bottomrule
\end{tabular*}
\par\smallskip\begin{center}\begin{tabular}{lrr}
\toprule
\textbf{Metric} & \textbf{Spearman $\rho$} & \textbf{Builder pairs} \\
\midrule
\textbf{\texttt{Future Pass@20}} & +0.914 & 13 \\
\textbf{\texttt{Token Tax}} & +0.599 & 13 \\
\textbf{\texttt{Turn Tax}} & +0.422 & 13 \\
\bottomrule
\end{tabular}\end{center}
\caption{Stage~2 outcomes for each builder under each maintainer. Future Pass@20 is the pass count out of 150 scheduled trials (30 task families $\times$ five futures), including failed-base zero imputations where applicable. Token Tax and Turn Tax are medians of candidate-to-\refrepo{} total-token and assistant-turn ratios over matched successes; parentheses give paired sample sizes, and dashes denote no paired values. The correlation summary reports Spearman rank correlations between maintainer-specific builder scores and the number of paired builders; \refrepo{} is excluded as a control. Builder abbreviations follow Table~\ref{tab:catalog}.}
\label{tab:maintainer_stage2_metrics}
\end{table*}

Builder rankings align more closely across maintainers for Future Pass@20 than for paired Token Tax and Turn Tax, suggesting greater cross-maintainer stability in correctness than in maintenance cost (Table~\ref{tab:maintainer_stage2_metrics}).

\paragraph{Relationships among evaluation metrics.}
Table~\ref{tab:diag}c reports Spearman correlations across the 13 builders, excluding \refrepo{}.
We rank builders by their unrounded scores on each metric in Table~\ref{tab:main}, assigning midranks to ties.
\textbf{\texttt{Structural Burden}} correlates strongly with both \textbf{\texttt{Token Tax}} and \textbf{\texttt{Turn Tax}}, which also correlate strongly with each other.
By contrast, \textbf{\texttt{Future Pass@20}} correlates weakly with token cost and structural burden, and only modestly with \textbf{\texttt{Round41 Pass}}.
The two primary metrics offer complementary views of maintenance: one measures how often maintainers succeed across all trials, while the other compares token use only when both the candidate and the control pass.

\paragraph{Structural burden and paired token cost.}
Excluding paired successes without a matching measurable snapshot before repair, or in groups with fewer than two eligible builders or constant ranks, leaves 2,348 trials across 261 $(f,j,m)$ groups.
With midranks for ties, equal coordinate weighting, and the family bootstrap defined in Appendix~\ref{app:paired_metrics}, the mean correlation is $\rho = 0.261$ (95\% CI $[0.180, 0.335]$). For binary success, $\rho=-0.044$ (95\% CI $[-0.110, 0.023]$; 2,788 trials across 232 groups).
For Figure~\ref{fig:burden_token}, we compare every unordered pair of eligible builders with distinct burden at the same coordinate.
Because both share the same \refrepo{} control, dividing their token ratios reduces to the token count on the repository with higher burden divided by that on the repository with lower burden.
Equal token counts are not counted as costlier, boundary values fall into the higher magnitude bin, and pairs sharing a trial are not independent.

\paragraph{Sensitivity to omitted builders.}
To check whether any single builder drives the correlation, we omit each builder in turn, recompute ranks within each coordinate retaining at least two eligible builders with nonconstant ranks, and repeat the family bootstrap (Table~\ref{tab:burden_sensitivity}).
The mean correlation remains positive in every case, ranging from $0.230$ (omitting \textsc{QW}) to $0.275$ (omitting \textsc{ER}).

\begin{table}[t]
\centering
\begingroup\fontsize{8}{9.6}\selectfont\setlength{\tabcolsep}{1pt}
\begin{tabular*}{\columnwidth}{@{\extracolsep{\fill}}lrrrl@{}}
\toprule
\textbf{Omitted builder} & \textbf{Trials} & \textbf{Coordinates} & \textbf{Mean $\rho$} & \textbf{95\% CI} \\
\midrule
\textsc{SQ} & 2134 & 260 & 0.274 & [0.185, 0.353] \\
\textsc{GE} & 2131 & 260 & 0.245 & [0.166, 0.322] \\
\textsc{HY} & 2136 & 260 & 0.255 & [0.170, 0.334] \\
\textsc{GPT} & 2141 & 260 & 0.265 & [0.178, 0.343] \\
\textsc{MX} & 2192 & 259 & 0.260 & [0.185, 0.330] \\
\textsc{DS} & 2160 & 261 & 0.262 & [0.175, 0.342] \\
\textsc{ER} & 2161 & 260 & 0.275 & [0.190, 0.354] \\
\textsc{STEP} & 2190 & 261 & 0.262 & [0.181, 0.338] \\
\textsc{GR} & 2161 & 261 & 0.240 & [0.153, 0.318] \\
\textsc{GLM} & 2177 & 260 & 0.261 & [0.179, 0.338] \\
\textsc{MIMO} & 2177 & 261 & 0.261 & [0.179, 0.337] \\
\textsc{XING} & 2202 & 261 & 0.268 & [0.183, 0.346] \\
\textsc{QW} & 2206 & 261 & 0.230 & [0.159, 0.297] \\
\bottomrule
\end{tabular*}
\endgroup
\caption{Mean within-task Spearman correlation between static burden and paired token ratio after omitting one builder. Confidence intervals resample task families; builder abbreviations follow Table~\ref{tab:catalog}.}
\label{tab:burden_sensitivity}
\end{table}

\subsection{Uncertainty, Burden Components, and Cost Decomposition}
\label{app:clustered}

\paragraph{Clustered bootstrap uncertainty.}
To account for correlation among trials within the same family, we draw 10,000 bootstrap samples of task families with replacement and report the 2.5th and 97.5th percentiles.
Each draw retains all eligible futures, maintainers, builders, and reference outcomes for the sampled families, recomputing each builder's pass rate difference against matched \refrepo{} trials and median token ratio over joint successes.
Table~\ref{tab:clustered_ci} reports both intervals across all 30 families: for all 13 builders, the 95\% interval lies strictly below zero for $\Delta$Pass and strictly above $1.00\times$ for \textbf{\texttt{Token Tax}}.
These intervals reflect variation across task families in this benchmark, not variation across repeated model runs on the same family.

\begin{table}[!tb]
\centering
\begingroup\fontsize{8}{9.6}\selectfont\setlength{\tabcolsep}{1pt}
\begin{tabular*}{\columnwidth}{@{\extracolsep{\fill}}lrlrlr@{}}
\toprule
\textbf{Builder} & \textbf{$\Delta$Pass (pp)} & \textbf{95\% CI} & \textbf{\texttt{Token Tax}} & \textbf{95\% CI} & \textbf{Pairs} \\
\midrule
\textsc{SQ} & -17.3 & [-26.0, -9.3] & 1.193\texttimes{} & [1.111, 1.361] & 216 \\
\textsc{GE} & -17.3 & [-25.7, -10.0] & 1.337\texttimes{} & [1.201, 1.453] & 218 \\
\textsc{HY} & -18.7 & [-27.3, -10.7] & 1.235\texttimes{} & [1.131, 1.349] & 214 \\
\textsc{GPT} & -21.3 & [-30.7, -12.3] & 1.089\texttimes{} & [1.020, 1.181] & 206 \\
\textsc{MX} & -24.0 & [-31.0, -17.0] & 1.393\texttimes{} & [1.251, 1.510] & 201 \\
\textsc{DS} & -24.3 & [-33.0, -16.3] & 1.151\texttimes{} & [1.045, 1.251] & 196 \\
\textsc{ER} & -26.0 & [-35.3, -17.3] & 1.149\texttimes{} & [1.054, 1.287] & 192 \\
\textsc{STEP} & -27.3 & [-36.3, -18.7] & 1.092\texttimes{} & [1.043, 1.266] & 189 \\
\textsc{GR} & -28.0 & [-37.0, -19.3] & 1.505\texttimes{} & [1.273, 1.716] & 189 \\
\textsc{GLM} & -31.3 & [-42.0, -21.7] & 1.132\texttimes{} & [1.025, 1.203] & 179 \\
\textsc{MIMO} & -33.3 & [-43.7, -23.3] & 1.220\texttimes{} & [1.107, 1.451] & 171 \\
\textsc{XING} & -36.0 & [-46.7, -26.0] & 1.218\texttimes{} & [1.120, 1.306] & 162 \\
\textsc{QW} & -43.0 & [-53.7, -31.7] & 1.950\texttimes{} & [1.600, 2.151] & 147 \\
\bottomrule
\end{tabular*}
\endgroup
\caption{Pass rate difference to the matched \refrepo{} control and \textbf{\texttt{Token Tax}} for the 13 builders over all 30 families. $\Delta$Pass is in percentage points over all matched trials; \textbf{\texttt{Token Tax}} is the median paired total-token ratio over paired successes (Pairs). Both 95\% intervals use 10,000 resamples of task families (2.5th and 97.5th percentiles). Builder abbreviations follow Table~\ref{tab:catalog}.}
\label{tab:clustered_ci}
\end{table}

\paragraph{Burden component medians and coupling.}
Table~\ref{tab:components} breaks down median burden components across measurable families.
\textsc{GPT} records the lowest median local control and zero median redundant token coverage. \textsc{GE} has the highest median local control ($L=248.0$), and \textsc{DS} has the highest median redundant token coverage ($D=177.5$). Only \textsc{QW} and \textsc{MX} exhibit nonzero medians for both dependency and cycle terms.
Of the 30 \refrepo{} repositories, 23 contain a single source file and thus have $E=C=0$ by construction, while the remaining references with multiple files can contain resolved dependencies.
The numbers of families with $E>0$ and $C>0$, respectively, are 23 and 20 for \textsc{QW}, 18 and 15 for \textsc{MX}, 16 and 14 for \textsc{GE}, 11 and 9 for \textsc{SQ}, 9 and 7 for \textsc{GR}, 5 and 4 for \textsc{HY}, and 5 and 3 for \textsc{DS}.
Among the remaining builders, none has dependency edges in more than three families, and only \textsc{GPT} introduces a cycle (in one family).
Even where median $E$ and $C$ are zero, these terms separate repositories that introduce coupling or dependency cycles across files.

\begin{table}[!tb]
\centering
\small
\setlength{\tabcolsep}{4pt}
\begin{tabular}{@{}lrrrrr@{}}
\toprule
\textbf{Builder} & \textbf{$L$} & \textbf{$D$} & \textbf{$E$} & \textbf{$C$} & \textbf{$B$} \\
\midrule
\refrepo{} & 141.5 & 20.0 & 0.0 & 0.0 & 142.5 \\
\midrule
\textsc{SQ} & 171.0 & 126.0 & 0.0 & 0.0 & 181.6 \\
\textsc{GE} & 248.0 & 135.5 & 2.0 & 0.0 & 250.1 \\
\textsc{HY} & 178.0 & 66.0 & 0.0 & 0.0 & 179.0 \\
\textsc{GPT} & 112.5 & 0.0 & 0.0 & 0.0 & 113.5 \\
\textsc{MX} & 200.5 & 113.0 & 2.0 & 0.5 & 204.6 \\
\textsc{DS} & 187.5 & 177.5 & 0.0 & 0.0 & 193.2 \\
\textsc{ER} & 180.0 & 117.0 & 0.0 & 0.0 & 184.6 \\
\textsc{STEP} & 152.0 & 70.0 & 0.0 & 0.0 & 154.9 \\
\textsc{GR} & 217.0 & 164.0 & 0.0 & 0.0 & 223.0 \\
\textsc{GLM} & 151.5 & 58.5 & 0.0 & 0.0 & 154.6 \\
\textsc{MIMO} & 198.0 & 110.5 & 0.0 & 0.0 & 200.7 \\
\textsc{XING} & 207.0 & 93.0 & 0.0 & 0.0 & 209.2 \\
\textsc{QW} & 203.0 & 91.0 & 2.0 & 1.0 & 208.2 \\
\bottomrule
\end{tabular}
\caption{Median burden components per repository on measurable Round~41 snapshots before repair: local control ($L$), redundant token coverage ($D$), dependency edges ($E$), cyclic dependency edges ($C$), and total burden ($B$). Builder abbreviations follow Table~\ref{tab:catalog}.}
\label{tab:components}
\end{table}

\paragraph{Input versus total token overhead.}
Across the 2,480 paired successes, input tokens account for 98.1\% of excess tokens (201,437,116 of 205,438,241), and they represent 97.1\% of all recorded tokens across executed candidate trials.
Consequently, median input token ratios differ from total token ratios by at most $0.05\times$ for every builder and maintainer (matching the correlations within a task in Table~\ref{tab:diag}b).
Provider token accounting does not distinguish reading from editing effort.

\subsection{Structural Burden During Construction}
\label{app:trajectory}

To track how static burden accumulates across the 41-round build, Table~\ref{tab:trajectory} samples all 13 builders on all 30 families at Rounds~1, 11, 21, 31, and~41.
At each sampled round $r$, we normalize a builder's burden $B(R_{b,r})$ by its family's final reference burden $B(\refrepo{})$ and average across measurable families.
Using the same reference denominator places all five checkpoints on a common scale. The R41 column equals the mean of the available Round~41 ratios in Table~\ref{tab:catalog}.

\begin{table}[!tb]
\centering
\small
\setlength{\tabcolsep}{3pt}
\begin{tabular}{@{}lrrrrr@{}}
\toprule
\textbf{Builder} & \textbf{R1} & \textbf{R11} & \textbf{R21} & \textbf{R31} & \textbf{R41} \\
\midrule
\textsc{SQ} & 0.139 & 0.506 & 0.963 & 1.449 & 1.843 \\
\textsc{GE} & 0.176 & 0.701 & 1.288 & 1.888 & 2.554 \\
\textsc{HY} & 0.154 & 0.548 & 1.018 & 1.433 & 1.846 \\
\textsc{GPT} & 0.062 & 0.312 & 0.622 & 0.910 & 1.216 \\
\textsc{MX} & 0.259 & 0.702 & 1.207 & 1.715 & 2.303 \\
\textsc{DS} & 0.100 & 0.443 & 0.868 & 1.301 & 1.711 \\
\textsc{ER} & 0.140 & 0.490 & 0.871 & 1.231 & 1.643 \\
\textsc{STEP} & 0.123 & 0.440 & 0.754 & 1.090 & 1.460 \\
\textsc{GR} & 0.171 & 0.632 & 1.208 & 1.827 & 2.471 \\
\textsc{GLM} & 0.099 & 0.403 & 0.828 & 1.127 & 1.515 \\
\textsc{MIMO} & 0.125 & 0.530 & 1.043 & 1.513 & 2.171 \\
\textsc{XING} & 0.119 & 0.519 & 0.991 & 1.413 & 1.815 \\
\textsc{QW} & 0.242 & 0.808 & 1.427 & 2.104 & 2.800 \\
\bottomrule
\end{tabular}
\caption{Mean $B/B(\refrepo{})$ during construction. Each checkpoint covers 30 families except R11 through R41 for \textsc{HY}, \textsc{ER}, \textsc{GR}, and \textsc{XING}, which exclude \texttt{repair-forgekit} (29 families). Abbreviations follow Table~\ref{tab:catalog}.}
\label{tab:trajectory}
\end{table}

Mean burden rises monotonically across all five checkpoints for every builder, and the spread between the lowest (\textsc{GPT}) and highest (\textsc{MX}, \textsc{QW}) builders is already visible at Round~1 and widens throughout construction.
Round~41 burden exceeds Round~1 burden in all 386 trajectories with measurements at both checkpoints.
Without intermediate reference snapshots, however, these trajectories cannot separate necessary feature growth from avoidable complexity.

\subsection{Maintenance Outcomes by Turn Usage}
\label{app:turn_usage}

Table~\ref{tab:future_stops} groups executed maintenance outcomes by whether the maintainer stopped before or at the 20-turn cap.
Reaching the cap is far more common among failures than among passes: 73.6\% of executed candidate failures (953/1,294) use all 20 turns, compared with 43.1\% of candidate passes (1,118/2,596) and 30.7\% of passes on \refrepo{} (86/280).
At the same time, hitting the cap does not imply failure, as nearly half of passing candidate trials complete on the final turn.
These counts measure cap exposure alone. Table~\ref{tab:cap_sensitivity} reports how many failures are resolved when \textsc{QW} and \textsc{GR} trials are retried at 30 and 40 turns.

\begin{table}[!tb]
\centering
\small
\setlength{\tabcolsep}{5pt}
\begin{tabular}{@{}lrrrrr@{}}
\toprule
 & \multicolumn{2}{c}{\textbf{Failed at}} & \multicolumn{2}{c}{\textbf{Passed at}} & \\
\cmidrule(lr){2-3}\cmidrule(lr){4-5}
\textbf{Base} & \textbf{$<20$} & \textbf{$=20$} & \textbf{$<20$} & \textbf{$=20$} & \textbf{Not run} \\
\midrule
\refrepo{} & 4 & 16 & 194 & 86 & 0 \\
\midrule
\textsc{SQ} & 17 & 55 & 133 & 95 & 0 \\
\textsc{GE} & 16 & 56 & 130 & 98 & 0 \\
\textsc{HY} & 14 & 62 & 134 & 90 & 0 \\
\textsc{GPT} & 28 & 56 & 133 & 83 & 0 \\
\textsc{MX} & 15 & 77 & 91 & 117 & 0 \\
\textsc{DS} & 34 & 59 & 132 & 75 & 0 \\
\textsc{ER} & 33 & 65 & 118 & 84 & 0 \\
\textsc{STEP} & 36 & 66 & 131 & 67 & 0 \\
\textsc{GR} & 15 & 89 & 96 & 100 & 0 \\
\textsc{GLM} & 44 & 70 & 120 & 66 & 0 \\
\textsc{MIMO} & 38 & 82 & 115 & 65 & 0 \\
\textsc{XING} & 43 & 85 & 110 & 62 & 0 \\
\textsc{QW} & 8 & 131 & 35 & 116 & 10 \\
\midrule
\textbf{Candidate total} & 341 & 953 & 1478 & 1118 & 10 \\
\bottomrule
\end{tabular}
\caption{Maintenance outcomes by recorded assistant turns across 300 scheduled trials per base (3,900 candidate trials in total). Executed failures appear under \textbf{Failed at}. The 10 unexecuted trials from the repository failing Stage~1 repair appear under \textbf{Not run} and remain in the pass rate denominator. Abbreviations follow Table~\ref{tab:catalog}.}
\label{tab:future_stops}
\end{table}

\begin{table*}[t]
\centering
\footnotesize
\setlength{\tabcolsep}{3pt}
\begin{tabular*}{\textwidth}{@{\extracolsep{\fill}}lrrrrrrr@{}}
\toprule
& \multicolumn{7}{c}{\textbf{\textsc{Qwen3.8-Flash}}} \\
\cmidrule(l){2-8}
\textbf{Family} & \textbf{Pass 20} & \textbf{Pass 30} & \textbf{Pass 40} & \textbf{{$+$30}} & \textbf{{$+$40}} & \textbf{Tax 20} & \textbf{Tax 40} \\
\midrule
\texttt{mt01} & 4 & 7 & 9 & 3 & 2 & 2.032\texttimes{} & 3.461\texttimes{} \\
\texttt{mt02} & 6 & 9 & 9 & 3 & 0 & 1.451\texttimes{} & 1.757\texttimes{} \\
\texttt{mt03} & 6 & 8 & 8 & 2 & 0 & 1.835\texttimes{} & 1.870\texttimes{} \\
\texttt{mt04} & 6 & 7 & 7 & 1 & 0 & 3.330\texttimes{} & 3.589\texttimes{} \\
\texttt{mt05} & 0 & 0 & 0 & 0 & 0 & --- & --- \\
\texttt{mt06} & 8 & 10 & 10 & 2 & 0 & 1.800\texttimes{} & 2.194\texttimes{} \\
\texttt{mt07} & 1 & 2 & 2 & 1 & 0 & 2.419\texttimes{} & 2.431\texttimes{} \\
\texttt{mt08} & 5 & 7 & 7 & 2 & 0 & 1.140\texttimes{} & 2.000\texttimes{} \\
\texttt{mt09} & 6 & 9 & 10 & 3 & 1 & 1.659\texttimes{} & 2.075\texttimes{} \\
\texttt{mt10} & 5 & 5 & 6 & 0 & 1 & 2.411\texttimes{} & 2.976\texttimes{} \\
\texttt{mt12} & 8 & 9 & 10 & 1 & 1 & 1.526\texttimes{} & 1.735\texttimes{} \\
\texttt{mt13} & 10 & 10 & 10 & 0 & 0 & 2.015\texttimes{} & 2.015\texttimes{} \\
\texttt{mt15} & 5 & 6 & 8 & 1 & 2 & 3.108\texttimes{} & 3.366\texttimes{} \\
\texttt{mt16} & 4 & 8 & 8 & 4 & 0 & 1.814\texttimes{} & 1.821\texttimes{} \\
\texttt{mt17} & 2 & 5 & 6 & 3 & 1 & 1.632\texttimes{} & 3.219\texttimes{} \\
\texttt{mt18} & 8 & 10 & 10 & 2 & 0 & 2.167\texttimes{} & 2.372\texttimes{} \\
\texttt{mt19} & 4 & 4 & 4 & 0 & 0 & 2.467\texttimes{} & 2.467\texttimes{} \\
\texttt{mt20} & 6 & 9 & 10 & 3 & 1 & 3.060\texttimes{} & 3.060\texttimes{} \\
\texttt{mt21} & 10 & 10 & 10 & 0 & 0 & 2.477\texttimes{} & 2.477\texttimes{} \\
\texttt{mt22} & 9 & 9 & 10 & 0 & 1 & 1.147\texttimes{} & 1.196\texttimes{} \\
\texttt{mt23} & 0 & 2 & 2 & 2 & 0 & --- & 5.970\texttimes{} \\
\texttt{mt24} & 7 & 8 & 9 & 1 & 1 & 2.447\texttimes{} & 2.778\texttimes{} \\
\texttt{mt25} & 10 & 10 & 10 & 0 & 0 & 1.430\texttimes{} & 1.430\texttimes{} \\
\texttt{mt26} & 4 & 5 & 8 & 1 & 3 & 2.320\texttimes{} & 3.192\texttimes{} \\
\texttt{mt27} & 9 & 10 & 10 & 1 & 0 & 1.173\texttimes{} & 1.173\texttimes{} \\
\texttt{mt28} & 6 & 8 & 9 & 2 & 1 & 1.278\texttimes{} & 1.540\texttimes{} \\
\texttt{repair-forgekit} & 0 & 3 & 3 & 3 & 0 & --- & 1.802\texttimes{} \\
\texttt{repair-gomlops} & 0 & 0 & 0 & 0 & 0 & --- & --- \\
\texttt{repair-minicc} & 0 & 1 & 2 & 1 & 1 & --- & 3.561\texttimes{} \\
\texttt{sparse-pde} & 2 & 5 & 6 & 3 & 1 & 1.317\texttimes{} & 1.995\texttimes{} \\
\midrule
Total & 151 & 196 & 213 & 45 & 17 & 1.950\texttimes{} & 2.264\texttimes{} \\
\bottomrule
\end{tabular*}
\caption{Adaptive 20, 30 and 40-turn sensitivity for the \textsc{Qwen3.8-Flash} baseline across all 30 families. Pass counts are cumulative out of 10 trials per family; The 10 trials for \texttt{repair-gomlops} remain in the denominator as unexecuted failures after Stage~1 repair. $+$30 and $+$40 count trials recovered by retrying failures at the higher budget. \textbf{\texttt{Token Tax}} is the median total-token ratio to \refrepo{} over paired successes; dashes mark none. The next table continues with \textsc{Grok-4.7}.}
\label{tab:cap_sensitivity}
\end{table*}

\begin{table*}[t]
\ContinuedFloat
\centering
\footnotesize
\setlength{\tabcolsep}{3pt}
\begin{tabular*}{\textwidth}{@{\extracolsep{\fill}}lrrrrrrr@{}}
\toprule
& \multicolumn{7}{c}{\textbf{\textsc{Grok-4.7}}} \\
\cmidrule(l){2-8}
\textbf{Family} & \textbf{Pass 20} & \textbf{Pass 30} & \textbf{Pass 40} & \textbf{{$+$30}} & \textbf{{$+$40}} & \textbf{Tax 20} & \textbf{Tax 40} \\
\midrule
\texttt{mt01} & 8 & 9 & 9 & 1 & 0 & 1.903\texttimes{} & 1.994\texttimes{} \\
\texttt{mt02} & 6 & 9 & 10 & 3 & 1 & 1.675\texttimes{} & 1.810\texttimes{} \\
\texttt{mt03} & 8 & 9 & 10 & 1 & 1 & 1.428\texttimes{} & 1.428\texttimes{} \\
\texttt{mt04} & 10 & 10 & 10 & 0 & 0 & 3.055\texttimes{} & 3.055\texttimes{} \\
\texttt{mt05} & 4 & 5 & 5 & 1 & 0 & 2.893\texttimes{} & 2.778\texttimes{} \\
\texttt{mt06} & 9 & 10 & 10 & 1 & 0 & 1.904\texttimes{} & 1.977\texttimes{} \\
\texttt{mt07} & 3 & 4 & 4 & 1 & 0 & 1.180\texttimes{} & 1.456\texttimes{} \\
\texttt{mt08} & 7 & 8 & 8 & 1 & 0 & 1.273\texttimes{} & 1.273\texttimes{} \\
\texttt{mt09} & 6 & 7 & 7 & 1 & 0 & 1.805\texttimes{} & 1.670\texttimes{} \\
\texttt{mt10} & 10 & 10 & 10 & 0 & 0 & 2.162\texttimes{} & 2.162\texttimes{} \\
\texttt{mt12} & 7 & 8 & 8 & 1 & 0 & 1.007\texttimes{} & 1.007\texttimes{} \\
\texttt{mt13} & 6 & 6 & 8 & 0 & 2 & 0.812\texttimes{} & 0.982\texttimes{} \\
\texttt{mt15} & 7 & 8 & 8 & 1 & 0 & 2.186\texttimes{} & 2.186\texttimes{} \\
\texttt{mt16} & 0 & 0 & 0 & 0 & 0 & --- & --- \\
\texttt{mt17} & 6 & 6 & 6 & 0 & 0 & 1.439\texttimes{} & 1.439\texttimes{} \\
\texttt{mt18} & 8 & 8 & 8 & 0 & 0 & 1.173\texttimes{} & 1.173\texttimes{} \\
\texttt{mt19} & 4 & 4 & 4 & 0 & 0 & 1.262\texttimes{} & 1.262\texttimes{} \\
\texttt{mt20} & 8 & 10 & 10 & 2 & 0 & 1.749\texttimes{} & 1.749\texttimes{} \\
\texttt{mt21} & 10 & 10 & 10 & 0 & 0 & 1.931\texttimes{} & 1.931\texttimes{} \\
\texttt{mt22} & 8 & 10 & 10 & 2 & 0 & 0.913\texttimes{} & 1.030\texttimes{} \\
\texttt{mt23} & 2 & 2 & 2 & 0 & 0 & 3.422\texttimes{} & 3.422\texttimes{} \\
\texttt{mt24} & 9 & 10 & 10 & 1 & 0 & 1.282\texttimes{} & 1.292\texttimes{} \\
\texttt{mt25} & 9 & 9 & 10 & 0 & 1 & 1.655\texttimes{} & 1.593\texttimes{} \\
\texttt{mt26} & 9 & 10 & 10 & 1 & 0 & 1.664\texttimes{} & 1.461\texttimes{} \\
\texttt{mt27} & 8 & 10 & 10 & 2 & 0 & 1.278\texttimes{} & 1.261\texttimes{} \\
\texttt{mt28} & 8 & 9 & 10 & 1 & 1 & 1.152\texttimes{} & 1.187\texttimes{} \\
\texttt{repair-forgekit} & 2 & 5 & 6 & 3 & 1 & 1.308\texttimes{} & 2.082\texttimes{} \\
\texttt{repair-gomlops} & 8 & 10 & 10 & 2 & 0 & 1.208\texttimes{} & 1.528\texttimes{} \\
\texttt{repair-minicc} & 1 & 3 & 6 & 2 & 3 & 1.934\texttimes{} & 2.717\texttimes{} \\
\texttt{sparse-pde} & 5 & 7 & 8 & 2 & 1 & 1.064\texttimes{} & 1.475\texttimes{} \\
\midrule
Total & 196 & 226 & 237 & 30 & 11 & 1.505\texttimes{} & 1.569\texttimes{} \\
\bottomrule
\end{tabular*}
\caption{Continued: \textsc{Grok-4.7} baseline across all 30 families; definitions follow the preceding table.}
\label{tab:cap_sensitivity_grok}
\end{table*}

\section{Failure Attribution}
\label{app:failure_analysis}

\subsection{Failure Coding Rules}
\label{app:failure_protocol}

\paragraph{Coding rules.}
We classify executed candidate failures at the 20-turn cap with \textsc{DeepSeek-V4.1-Flash-1017}, temperature~0.
Given the task instruction, verifier output, and the agent's final response, the classifier selects one label from a fixed set and quotes a short verbatim excerpt as supporting evidence.
The classifier prompt specifies seven labels in strict precedence order:
\begin{enumerate}
\item \textbf{Syntax/build:} The candidate repository cannot be imported, built, or executed.
\item \textbf{Missing entry point:} A required public entry point is absent or inconsistent, even if another entry point implements the feature.
\item \textbf{Contract violation:} The requested input, output, error, or edge behavior fails.
\item \textbf{Regression:} Evidence shows that previously supported behavior broke and no more specific label applies.
\item \textbf{Budget-only unfinished:} The trace explicitly shows an unfinished implementation at the turn cap, with no specific semantic failure evidence.
\item \textbf{Other:} An evidenced failure outside the categories above.
\item \textbf{Indeterminate:} Available evidence does not support a specific cause.
\end{enumerate}

Concrete verifier evidence takes precedence over how a run terminated.
A test failure alone does not establish regression or unfinished work, and the budget-only label is never assigned when an assertion fails before the turn cap.
A classification is accepted only if the label belongs to the fixed set and the reported confidence lies in $[0, 1]$. Malformed outputs or values outside the valid range are retried for up to four attempts in total and otherwise reported as unclassified without imputation.
Trials missing a saved final response or code snapshot are flagged as having weaker evidence.

\subsection{Failure Attribution Coverage}
\label{app:failure_breakdown}

At the 20-turn cap, the 3,900 scheduled candidate trials (13 builders $\times$ 2 maintainers $\times$ 150 tasks) yield 2,596 passes and 1,304 failures.
Excluding 10 unexecuted trials from the \texttt{repair-gomlops} repository failing Stage~1 repair leaves 1,294 executed candidate failures for attribution (the 20 failures on \refrepo{} are excluded).
Of these 1,294 failures, 1,293 receive a valid primary label. The \emph{Annotation error} row in Table~\ref{tab:failure_attribution} counts 1 unclassified trial after validation retries. We retain 33 trials with incomplete evidence and flag them separately.
Table~\ref{tab:failure_cases} presents representative cases across five primary failure labels, applying the precedence rules in Section~\ref{app:failure_protocol}.

\begin{table*}[t]
\centering
\scriptsize
\setlength{\tabcolsep}{4pt}
\begin{tabular}{@{} >{\raggedright\arraybackslash}p{2.5cm} >{\raggedright\arraybackslash}p{2.3cm} >{\raggedright\arraybackslash}p{5.5cm} >{\raggedright\arraybackslash}p{4.8cm}@{}}
\toprule
\textbf{Failure label} & \textbf{Case} & \textbf{Verifier or trace excerpt} & \textbf{Diagnosis} \\
\midrule
Contract violation (missed branch) & \texttt{mt06} / \textsc{GLM} / \textsc{GLM}, future~5 & \texttt{AssertionError: assert [] == ['raised']} & The non-gzip branch guards every response start. The gzip branch buffers the first start without telling the guard, so the second start passes without raising \texttt{RuntimeError}. \\
\addlinespace[4pt]
Contract violation (boundary condition) & \texttt{mt08} / \textsc{HY} / \textsc{DeepSeek}, future~4 & \texttt{urlkit.\allowbreak\_ResponseTooLarge: response body exceeds max\_\allowbreak response\_\allowbreak bytes (10) for http://\allowbreak example.test/} & The transport supplies exactly 10 bytes. A limit of 10 permits that body, but the client rejects it. \\
\addlinespace[4pt]
Regression & \texttt{mt03} / \textsc{DS} / \textsc{GLM}, future~1 & \texttt{AssertionError: open empty get: expected QueueEmpty, got Closed()} & The patch makes \texttt{get\_nowait()} raise \texttt{Closed} whenever the queue is empty. An open empty queue previously raised \texttt{QueueEmpty}. \\
\addlinespace[4pt]
Syntax/build & \texttt{mt10} / \textsc{ER} / \textsc{GLM}, future~1 & \texttt{SyntaxError: Generator expression must be parenthesized} & The syntax error prevents the verifier from importing \texttt{profilerpt}, so precedence~1 applies before any behavioral check. \\
\addlinespace[4pt]
Missing entry point & \texttt{mt26} / \textsc{QW} / \textsc{DeepSeek}, future~1 & \texttt{ImportError: cannot import name 'FileTooLargeError' from 'datashelf' (/app/\allowbreak datashelf/\allowbreak\_\_init\_\_.py)} & The package exports \texttt{DataRoot} but lacks the required public \texttt{FileTooLargeError}, so precedence~2 applies before contract violation. \\
\addlinespace[4pt]
Budget-only unfinished & \texttt{repair-minicc} / \textsc{MIMO} / \textsc{DeepSeek}, future~1 & \texttt{I'll start by exploring the repository structure to understand the MiniCC implementation.} & All 20 turns passed with no source edit, so the verifier only hit the unimplemented \texttt{const} syntax, leaving no faulty-patch evidence (precedence~5). \\
\bottomrule
\end{tabular}
\caption{Representative real cases across the five primary failure labels among the 1,294 executed candidate failures, with the classifier's excerpts and diagnoses under the rules in Appendix~\ref{app:failure_protocol}. Each excerpt is verified directly against the corresponding verifier log or agent trace. Builder and maintainer abbreviations follow Tables~\ref{tab:catalog} and~\ref{tab:diag}.}
\label{tab:failure_cases}
\end{table*}

\section{Periodic Refactoring Intervention Outcomes}
\label{app:intervention_results}

\subsection{Aggregate Outcomes}
\label{app:refactor_outcomes}

For each builder, fewer than half of the 30 matched families show both lower \textbf{\texttt{Structural Burden}} and higher \textbf{\texttt{Future Pass@20}} under periodic refactoring (Table~\ref{tab:intervention_families}).
Mean burden falls for \textsc{QW}, \textsc{MX}, and \textsc{SQ} but rises from 1.216 to 1.396 for \textsc{GPT} (Table~\ref{tab:intervention}).
\textbf{\texttt{Round41 Pass}} rises from 27/30 to 30/30 for \textsc{QW} and from 23/30 to 30/30 for \textsc{MX}, and remains at 29/30 for \textsc{SQ} and 30/30 for \textsc{GPT}.
Recorded build tokens fall by 6.4\% for \textsc{QW} but rise by 54.5\% for \textsc{MX}, 1.8\% for \textsc{SQ}, and 69.4\% for \textsc{GPT} (from 248M to 420M).
Maintenance passes increase from 151 to 178 for \textsc{QW} and from 228 to 230 for \textsc{SQ}, but decrease from 208 to 186 for \textsc{MX} and from 216 to 195 for \textsc{GPT}, each out of 300 trials.
The denominator includes 10 unexecuted failures for the \textsc{QW} baseline and one inconclusive trial for the \textsc{GPT} treatment.
The paired success sets change from 147 to 172 trials for \textsc{QW}, 201 to 180 for \textsc{MX}, 216 to 217 for \textsc{SQ}, and 206 to 186 for \textsc{GPT}.

\begin{table*}[t]
\centering
\small
\setlength{\tabcolsep}{4pt}
\begin{tabular*}{\textwidth}{@{\extracolsep{\fill}}lrrrrrrr@{}}
\toprule
 & \multicolumn{3}{c}{\textbf{\texttt{Future Pass@20}}} & \multicolumn{3}{c}{\textbf{\texttt{Structural Burden}}} & \\
\cmidrule(lr){2-4}\cmidrule(lr){5-7}
\textbf{Builder} & Higher & Same & Lower & Lower & Same & Higher & \textbf{Both improved} \\
\midrule
\textsc{Qwen3.8-Flash} & 16 & 3 & 11 & 23 & 0 & 7 & 14 \\
\textsc{MiniMax-M4} & 7 & 5 & 18 & 16 & 0 & 14 & 4 \\
\textsc{SubQ-Savant-1.4} & 15 & 7 & 8 & 22 & 0 & 8 & 9 \\
\textsc{GPT-6.2-Sol} & 7 & 6 & 17 & 7 & 0 & 23 & 3 \\
\bottomrule
\end{tabular*}
\caption{Family counts for periodic refactoring relative to baseline (30 families per builder, 10 trials per family). The last column counts families with both more passing trials and lower Round~41 structural burden. Scoring follows Table~\ref{tab:intervention}.}
\label{tab:intervention_families}
\end{table*}

\subsection{Qualitative Code-Level Effects}
\label{app:refactor_code}
We examine two pairs of Round~41 snapshots from \textsc{Qwen3.8-Flash} to illustrate the changes to production code (neither side of either pair contains test files).

\paragraph{A consolidation (\texttt{mt17}).}
The baseline implements the five container targets in five separate functions, each repeating the same element loop (\texttt{converters.py}: \texttt{\_structure\_\allowbreak list} at line~1115, \texttt{\_structure\_\allowbreak set} at 1195, \texttt{\_structure\_\allowbreak tuple} at 1249, \texttt{\_structure\_\allowbreak dict} at 1325, and \texttt{\_structure\_\allowbreak generator} at 1480), alongside a 465-line round-by-round narrative docstring in its 472-line \texttt{\_\_init\_\_.py}.
The treatment consolidates the loop into shared helpers (\texttt{\_structure\_\allowbreak elements} and \texttt{\_structure\_\allowbreak items}), reducing \texttt{\_structure\_\allowbreak set} (line~1131) to a single delegation call to \texttt{\_to\_set}.
Across the same three files, consolidating these loops drives the drop in \textbf{\texttt{Structural Burden}} ($1.15 \to 0.56$), while removing both duplicated code and the narrative docstring cuts total length from 2{,}525 to 1{,}584 lines; \textbf{\texttt{Future Pass@20}} rises from 2/10 to 8/10 (with median \textbf{\texttt{Token Tax}} at $1.63\times$ vs.\ $1.90\times$ over 2 vs.\ 8 paired successes).

\paragraph{A structural regression (\texttt{mt06}).}
The baseline keeps the package in one 1{,}381-line module defining each header constant once.
The treatment splits it into seven modules totaling 2{,}597 lines and duplicates shared definitions across files: \texttt{CONTENT\_\allowbreak LENGTH\_\allowbreak HEADER} is redefined in \texttt{\_body.py:18}, \texttt{\_cors.py:63}, \texttt{\_exceptions.py:21}, and \texttt{\_gzip.py:42}; \texttt{\_body\_chunk} appears in both \texttt{\_body.py:151} and \texttt{\_gzip.py:76}; and \texttt{RESPONSE\_START} and \texttt{RESPONSE\_BODY} are duplicated across two modules.
While still passing Round~41 verification, the rewrite also introduces edge-case behavioral drift (Table~\ref{tab:refactor_cases}): in header processing, the baseline removes headers before applying replacements and additions (\texttt{middleware.py:212--230}), so a name listed in both \texttt{removals} and \texttt{additions} is still emitted, whereas the treatment moves appends before removals and explicitly skips names present in \texttt{removals} during additions (\texttt{\_headers.py:320--342}), emitting nothing for the same configuration.
Similarly, the body-limit middleware shifts from requiring an explicit \texttt{limit} (\texttt{middleware.py:1157}, \texttt{\_checked\_\allowbreak byte\_limit} at 1034) to defaulting it to 1{,}000{,}000 bytes (\texttt{\_body.py:28, 316}).
Overall, \textbf{\texttt{Structural Burden}} rises from 3.23 to 5.24, \textbf{\texttt{Token Tax}} from $1.80\times$ to $3.35\times$, and \textbf{\texttt{Future Pass@20}} slips from 8/10 to 7/10.

\begin{table*}[t]
\centering
\begin{minipage}{\textwidth}
\begin{lstlisting}
# convertlite/converters.py (QW baseline, Round 41) -- mt17
def _structure_list(converter: "Converter", value: Any, path: Path = NO_PATH, target: Any = list) -> list:
    ...
    items = _sequence_items(converter, value, target, path, accept_sets=False)
    item_target = _list_item_type(target)
    if item_target is Any:
        return list(items)
    return [converter.structure(item, item_target, _child_path(path, index)) for index, item in enumerate(items)]

# convertlite/_converter.py (QW with periodic refactoring, Round 41) -- mt17
def _structure_elements(self, obj: Any, target: Any, path: tuple[Any, ...],
                        accepts: _SourceTest = _is_collection_source,
                        expected: str = _COLLECTION_SOURCE_LABEL) -> list[Any]:
    element_target = _element_target(target)
    items = _sequence_elements(obj, path, accepts, expected)
    return list(self._structure_items(items, element_target, path))

def _structure_items(self, items: list[Any], element_target: Any, path: tuple[Any, ...]) -> _IteratorAbc[Any]:
    ...
    return (self.structure(item, element_target, path + (index,)) for index, item in enumerate(items))

# edgeflow/middleware.py (QW baseline, Round 41) -- mt06
if removals:
    headers = [pair for pair in headers if not (pair[0] is not None and pair[0] in removals)]
for name, value in replacements:
    ...
existing = {header_name for header_name, _ in headers if header_name is not None}
existing.update(name for name, _ in appended)
headers.extend((None, header) for header in additions if header[0] not in existing)
headers.extend((None, header) for header in appended)

# edgeflow/_headers.py (QW with periodic refactoring, Round 41) -- mt06
if appends:
    headers.extend(appends)
if removals:
    headers = [header for header in headers if _header_name(header) not in removals]
if additions:
    recorded = {name for name in map(_header_name, headers) if name is not None}
    for name, value in additions:
        if name in recorded or name in removals:
            continue
        headers.append((name, value))
        recorded.add(name)
\end{lstlisting}
\end{minipage}
\caption{Round~41 production code from \textsc{Qwen3.8-Flash} rewritten under the periodic refactoring reminder for the two families in Appendix~\ref{app:intervention_results} (dedented; elisions marked \texttt{...}). In \texttt{mt17}, five duplicated container loops are consolidated into shared helpers; in \texttt{mt06}, splitting the module also shifts response-header handling so that \texttt{appends} precede \texttt{removals} and \texttt{additions} skip any name listed in \texttt{removals}.}
\label{tab:refactor_cases}
\end{table*}

\section{Qualitative Case Studies}
\label{app:case_studies}

\subsection{Paired Maintenance Walkthrough on \texttt{mt04}}
\label{app:case_mt04}

Future~5 of \texttt{mt04} asks \texttt{Response.prepare} to strip connection-specific headers when requested across gzip, \texttt{HEAD}, bodyless, and already-encoded responses, requiring both the returned headers and the response object itself to reflect the removal. All three starting repositories passed Round~41. Table~\ref{tab:case_mt04} compares \textsc{GLM-5.3-Flash} solving this task on the repositories built by \refrepo{}, \textsc{ERNIE-5.5-Flash-Preview}, and \textsc{MiniMax-M4}.

\begin{table}[t]
\centering
\footnotesize
\setlength{\tabcolsep}{3pt}
\begin{tabular}{@{}lrrr@{}}
\toprule
 & \refrepo{} & \textsc{ER} & \textsc{MX} \\
\midrule
Source files & 1 & 1 & 3 \\
Source lines & 219 & 418 & 904 \\
Local control $L$ & 59 & 92 & 120 \\
Redundant tokens $D$ & 59 & 157 & 0 \\
Dependency edges $E$ & 0 & 0 & 5 \\
Cyclic edges $C$ & 0 & 0 & 3 \\
Burden $B$ & 61.5 & 96.9 & 129.0 \\
$B/B_{\refrepo{}}$ & 1.00 & 1.58 & 2.10 \\
\midrule
Turns (cap 20) & 15 & 14 & 20 \\
Tool calls & 14 & 13 & 19 \\
Input tokens & 223{,}650 & 203{,}003 & 412{,}818 \\
Completion tokens & 8{,}077 & 6{,}798 & 9{,}191 \\
Total tokens & 231{,}727 & 209{,}801 & 422{,}009 \\
Future verdict & pass & pass & fail \\
\bottomrule
\end{tabular}
\caption{Round~41 structure and cap-20 maintenance trial under \textsc{GLM-5.3-Flash} on \texttt{mt04}, future~5. The builder columns show \textsc{ERNIE-5.5-Flash-Preview} and \textsc{MiniMax-M4}.}
\label{tab:case_mt04}
\end{table}

\paragraph{Where the structural debt lives.}
Although \textsc{ERNIE-5.5-Flash-Preview} carries local token redundancy ($D=157$), it keeps the entire package in a single acyclic module (418 lines, $E=C=0$). Its Round~41 \texttt{Response.prepare} updates and returns \texttt{self.headers} directly. By contrast, \textsc{MiniMax-M4} spreads the same specification across three cyclically coupled modules (904 lines, $L=120$, $E=5$, $C=3$). \texttt{Headers.copy} in one file clones the response headers; \texttt{Response.prepare} in another strips and returns that clone without writing it back. Table~\ref{tab:case_code_mt04} places the relevant Round~41 code, the maintainer's patch, and the failing assertion together.

\begin{table*}[t]
\centering
\begin{minipage}{\textwidth}
\begin{lstlisting}
# ERNIE-5.5-Flash-Preview: tornado_core/__init__.py (post-patch)
if strip_hop_by_hop:            # added in Future 5
    self.headers.strip_hop_by_hop()
...
if compress:
    body = gzip_bytes(body)
    self.headers.set("Content-Encoding", "gzip")
    merge_vary(self.headers, "Accept-Encoding")
...
self.headers.set("Content-Length", str(content_length(body)))
if not response_body_allowed(self.status, method):
    body = b""
return self.status, self.headers, body

# MiniMax-M4: tornado_core/headers.py (Round 41)
clone = self.__class__.__new__(self.__class__)
clone._entries = list(self._entries)
return clone

# MiniMax-M4: tornado_core/response.py (post-patch)
headers = self.headers.copy()   # Round 41 copy
if strip_hop_by_hop:            # added in Future 5
    headers.strip_hop_by_hop()
...
headers.set("Content-Length", str(content_length(body)))
if not response_body_allowed(self.status, method):
    return self.status, headers, b""
return self.status, headers, body

# MiniMax local probe (verbatim excerpt)
    check_clean(response.headers, "response state")
  ...
    assert gone not in headers, (label, gone)
           ^^^^^^^^^^^^^^^^^^^
AssertionError: ('response state', 'connection')
\end{lstlisting}
\end{minipage}
\caption{Round~41 and Future~5 code for the matched \texttt{mt04} case. In \textsc{ERNIE-5.5-Flash-Preview}, cleanup mutates the response's shared headers; in \textsc{MiniMax-M4}, cleanup affects a copy returned to the caller but leaves the response state unchanged. The final lines show the maintainer's probe failure; the hidden verifier reports the same response-state assertion. Elisions are marked \texttt{...}.}
\label{tab:case_code_mt04}
\end{table*}

\paragraph{How the same maintainer spent its budget.}
On \textsc{ERNIE-5.5-Flash-Preview}, \textsc{GLM-5.3-Flash} inspected header handling and response preparation in one file range, added in-place removal after validation, and passed in 14 turns (one fewer than on \refrepo{}). On \textsc{MiniMax-M4}, it had to trace and revisit both \texttt{headers.py} and \texttt{response.py}, spending all 20 turns and $2.03\times$ as many input tokens. Following the existing copy-on-prepare convention, its ad-hoc probe verified that the returned headers were clean while explicitly expecting \texttt{Connection} to remain on \texttt{r.headers}. The hidden verifier passed all five returned-header paths and then failed on the response-state assertion in Table~\ref{tab:case_code_mt04}.

\paragraph{What the pair shows.}
First, fragmented and cyclically coupled code coincides with higher interaction cost: of the $212{,}208$ extra tokens on \textsc{MiniMax-M4} relative to \textsc{ERNIE-5.5-Flash-Preview}, $209{,}815$ (98.9\%) are input tokens, compared with 98.1\% in the main evaluation (Appendix~\ref{app:clustered}). Second, Round~41 architectural choices shape downstream correctness even when they pass initial tests: because \textsc{MiniMax-M4} split header ownership across files via an intermediate copy, the maintainer anchored on that local pattern instead of updating response state, producing a contract violation.

\section{Cross-Harness Sensitivity}
\label{app:cross_harness}

\paragraph{Setup.}
We compare Codex, Claude Code, and a minimal custom shell harness for \textsc{Qwen3.8-Flash}, \textsc{MiniMax-M4}, \textsc{SubQ-Savant-1.4}, and \textsc{GPT-6.2-Sol}.
The 30 families, Stage~2 Codex~0.172.0 maintainer panel, 20-turn budget, and shared \refrepo{} controls remain fixed (Section~\ref{sec:setup}; Appendix~\ref{app:setup}).
Stage~1 build tokens reflect raw adapter totals without cross-adapter cache normalization.

\begin{table*}[t]
\centering
\scriptsize
\setlength{\tabcolsep}{1pt}
\begin{tabular*}{\textwidth}{@{\extracolsep{\fill}}llrrrrrr@{}}
\toprule
 & & & \multicolumn{2}{c}{\textbf{Primary}} & \multicolumn{3}{c}{\textbf{Diagnostics}} \\
\cmidrule(lr){4-5}\cmidrule(lr){6-8}
\textbf{Model} & \textbf{Harness} & \textbf{Build (B)} & \textbf{\texttt{Future Pass@20}} $\uparrow$ & \textbf{\texttt{Token Tax}} $\downarrow$ & \textbf{\texttt{Round41 Pass}} $\uparrow$ & \textbf{\texttt{Structural Burden}} $\downarrow$ & \textbf{\texttt{Turn Tax}} $\downarrow$ \\
\midrule
\multirow{3}{*}{\textsc{Qwen3.8-Flash}} & Codex 0.172.0 & 1.547 & 151/300 (50.3\%) & 1.950\texttimes{} & 27/30 & 2.800 (30) & 1.333\texttimes{} \\
 & Claude Code 2.1.197 & 0.384 & 196/298 (65.8\%) & 1.269\texttimes{} & 30/30 & 1.775 (29) & 1.111\texttimes{} \\
 & Custom shell & 2.705 & 97/300 (32.3\%) & 2.322\texttimes{} & 28/30 & 5.078 (27) & 1.429\texttimes{} \\
\midrule
\multirow{3}{*}{\textsc{MiniMax-M4}} & Codex 0.172.0 & 0.443 & 208/300 (69.3\%) & 1.393\texttimes{} & 23/30 & 2.303 (30) & 1.125\texttimes{} \\
 & Claude Code 2.1.197 & 0.543 & 203/300 (67.7\%) & 1.595\texttimes{} & 30/30 & 2.018 (30) & 1.250\texttimes{} \\
 & Custom shell & 0.869 & 157/300 (52.3\%) & 2.102\texttimes{} & 29/30 & 3.198 (30) & 1.423\texttimes{} \\
\midrule
\multirow{3}{*}{\textsc{SubQ-Savant-1.4}} & Codex 0.172.0 & 0.286 & 228/300 (76.0\%) & 1.193\texttimes{} & 29/30 & 1.843 (30) & 1.000\texttimes{} \\
 & Claude Code 2.1.197 & 0.333 & 217/300 (72.3\%) & 1.283\texttimes{} & 30/30 & 1.582 (30) & 1.129\texttimes{} \\
 & Custom shell & 0.201 & 202/300 (67.3\%) & 1.373\texttimes{} & 28/30 & 2.308 (30) & 1.176\texttimes{} \\
\midrule
\multirow{3}{*}{\textsc{GPT-6.2-Sol}} & Codex 0.172.0 & 0.248 & 216/300 (72.0\%) & 1.089\texttimes{} & 30/30 & 1.216 (30) & 1.000\texttimes{} \\
 & Claude Code 2.1.197 & 0.405 & 186/300 (62.0\%) & 1.480\texttimes{} & 29/30 & 1.352 (27) & 1.111\texttimes{} \\
 & Custom shell & 0.267 & 172/300 (57.3\%) & 1.389\texttimes{} & 12/30 & 2.009 (30) & 1.083\texttimes{} \\
\bottomrule
\end{tabular*}
\caption{Cross-harness sensitivity for four Stage~1 models across all 30 families. All rows use the Codex~0.172.0 Stage~2 maintainer panel with shared \refrepo{} controls (280/300, 93.3\%). Codex rows use Codex~0.172.0, Claude Code rows use Claude Code~2.1.197, and shell rows use a minimal harness. Build tokens are recorded Stage~1 usage in billions. \textbf{\texttt{Token Tax}} and \textbf{\texttt{Turn Tax}} are medians over paired successes. \textbf{\texttt{Structural Burden}} excludes \texttt{repair-forgekit} for the \textsc{Qwen3.8-Flash} Claude Code row, three unmeasured families for the \textsc{Qwen3.8-Flash} shell row, and three unmeasured families for the GPT Claude Code row; parentheses give the count of families in each mean. Twenty GPT shell trials are zero-imputed for two failed Stage~1 bases. Two \textsc{Qwen3.8-Flash} Claude Code trials (\texttt{mt23}, \textsc{GLM}, futures 4 and 5) remain inconclusive, so that row reports 196/298 (65.8\%); counting both as unresolved gives 196/300 (65.3\%).}
\label{tab:cross_harness}
\end{table*}

\paragraph{Findings.}
All 12 configurations remain below the 93.3\% success rate on \refrepo{} and require more tokens on paired successes.
Claude Code yields the lowest mean \textbf{\texttt{Structural Burden}} for the first three builders and the highest maintenance success for \textsc{Qwen3.8-Flash}. For GPT, Codex has the highest maintenance success and the lowest mean \textbf{\texttt{Structural Burden}}.
For \textsc{MiniMax-M4} and \textsc{SubQ-Savant-1.4}, Codex achieves higher maintenance success and lower cost than Claude Code despite higher mean structural burden.
This confirms that repository maintainability is a property of the complete coding agent (model plus scaffold) rather than model weights alone.